\RequirePackage{fix-cm}

\documentclass[twocolumn,epjc3]{svjour3}  
\smartqed  % flush right qed marks, e.g. at end of proof
\RequirePackage{graphicx}
\usepackage{dcolumn}% Align table columns on decimal point
\usepackage[export]{adjustbox}
\usepackage{bm}% bold math
\usepackage{amssymb}
\usepackage{subfigure,dcolumn}
\usepackage{epstopdf}
\usepackage{mhchem}
\usepackage{upgreek}
\usepackage{tabularx} %Automatic line wrapping in tables. 
\usepackage{threeparttable} %Table footnotes. 
\usepackage{multirow} %Can merge rows in tables. 
\usepackage{booktabs}
\usepackage{verbatim}
\usepackage{color}
\usepackage{isotope}

\usepackage{textgreek}
\RequirePackage[numbers,sort&compress]{natbib}
\RequirePackage[colorlinks,citecolor=blue,urlcolor=blue,linkcolor=blue]{hyperref}
\newcommand{\micron}{\ensuremath{\upmu\mathrm{m}}} % micrometre
\journalname{Eur. Phys. J. C}
\begin{document}

\title{Radiation field characterization and measurement of interaction point properties with Timepix3 during Pb--Pb collisions within MoEDAL} %$\sqrt{s_{\mathrm{NN}}} = 5.02$\,TeV
\subtitle{}


\author{
        J.~Alexandre\thanksref{addr5}
        \and
        P.~Bene\v{s}\thanksref{addr1}
        \and
        B. Bergmann\thanksref{e1,addr1}
        \and
        A.~Bevan\thanksref{addr7}
        \and
        H.~Branzas\thanksref{addr9}
        \and
        P. Burian\thanksref{addr1,addr2}
        \and
        M.~Campbell\thanksref{addr10}
        \and
        S.~Cecchini\thanksref{addr6}
        \and
        Y.~M.~Cho\thanksref{addr11}
        \and
        V.~Constantinescu\thanksref{addr9}
        \and
        M.~de Montigny\thanksref{addr3}
        \and
        J.~R.~Ellis\thanksref{addr5,addr12}
        \and
        M.~Fairbairn\thanksref{addr5}
        \and
        D.~Felea\thanksref{addr9}
        \and
        M.~Frank\thanksref{addr13}
        \and
        D. Garvey\thanksref{addr4}
        \and
        J.~Hays\thanksref{addr7}
        \and
        J.~Janecek\thanksref{addr1}
        \and
        M.~Kalliokoski\thanksref{addr17}
        \and
        D.~H.~Lacarr\`ere\thanksref{addr10}
        \and
        C.~Leroy\thanksref{addr18,e2}
        \and
        G.~Levi\thanksref{addr8}
        \and
        P. M{\'a}nek\thanksref{addr1}
        \and
        A.~Margiotta\thanksref{addr8}
        \and
        R.~Mase\l{}ek\thanksref{addr19a}
        \and
        A.~Maulik\thanksref{addr3}
        \and
        N.~E.~Mavromatos\thanksref{addr5,addr27}
        \and
        L.~Millward\thanksref{addr7}
        \and
        V.~A.~Mitsou\thanksref{addr4}
        \and
        A.~Mukhopadhyay\thanksref{addr3}
        \and
        E.~Musumeci\thanksref{addr22}
        \and
        P.-P.~Ouimet\thanksref{addr23}
        \and
        J.~Papavassiliou\thanksref{addr4}
        \and
        L.~Patrizii\thanksref{addr6}
        \and
        G.~E.~P\u{a}v\u{a}la\c{s}\thanksref{addr9}
        \and
        J. Pinfold\thanksref{addr3}
        \and
        L.~A.~Popa\thanksref{addr9}
        \and
        S. Posp{\'i}\v{s}il\thanksref{addr1}
        \and
        A.~Rajantie\thanksref{addr15}
        \and
        R.~Ruiz de Austri\thanksref{addr4}
        \and
        Z.~Sahnoun\thanksref{addr8}
        \and
        M.~Sakellariadou\thanksref{addr5}
        \and
        K.~Sakurai\thanksref{addr20}
        \and
        S.~Sarkar\thanksref{addr5}
        \and
        G.~Semenoff\thanksref{addr24}
        \and
        A.~Shaa\thanksref{addr3}
        \and
        G.~Sirri\thanksref{addr6}
        \and
        K.~Sliwa\thanksref{addr25}
        \and
        P. Smolyanskiy\thanksref{addr1}
        \and
        R. Soluk\thanksref{addr3}
        \and
        M.~Spurio\thanksref{addr8}
        \and
        M.~Staelens\thanksref{addr4}
        \and
        M.~Suk\thanksref{addr1}
        \and
        J.~A.~Tuszy\'nski\thanksref{addr3}
        \and
        V.~Vento\thanksref{addr4}
        \and
        O.~Vives\thanksref{addr4}
}

\thankstext{e1}{e-mail: benedikt.bergmann@utef.cvut.cz}
\thankstext{e2}{deceased}


\institute{Institute of Experimental and Applied Physics, Czech Technical University in Prague, Husova 240/5, Prague, Czech Republic\label{addr1}
           \and
           Faculty of Electrical Engineering, University of West Bohemia, Universitni 8, Pilsen, Czech Republic\label{addr2}
           \and
           Centre for Particle Physics, Physics Department, University of Alberta, Edmonton, Canada\label{addr3}
           \and
           Instituto de F\'isica Corpuscular (IFIC), CSIC--Universitat de Val\`encia, Valencia, Spain\label{addr4}
           \and
           Theoretical Particle Physics and Cosmology Group, Physics Department, King's College London, United Kingdom\label{addr5}
           \and
           INFN, Section of Bologna, Bologna, Italy\label{addr6}
           \and
           School of Physics and Astronomy, Queen Mary University of London, United Kingdom\label{addr7}
           \and
          Department of Physics and Astronomy, University of Bologna \& INFN, Section of Bologna, Italy\label{addr8}
           \and
           Institute of Space Science - INFLPR Subsidiary, M\u{a}gurele, Romania\label{addr9} %Institute of Space Science, Bucharest--M\u{a}gurele, Romania
           \and
           Experimental Physics Department, CERN, Geneva, Switzerland\label{addr10}
           \and
           School of Physics and Astronomy, Seoul National University, Seoul, Korea\label{addr11}
           \and
           Theoretical Physics Department, CERN, Geneva, Switzerland\label{addr12}
           \and
           Department of Physics, Concordia University, Montr\'eal, Qu\'ebec, Canada\label{addr13}
           \and
           Department of Physics, Imperial College London, United Kingdom\label{addr15}
           %\and
           %Department of Physics, University of Virginia, Charlottesville, Virginia, USA\label{addr16}
           \and
           Helsinki Institute of Physics, University of Helsinki, Helsinki, Finland\label{addr17}
           \and
           D\'epartement de Physique, Universit\'e de Montr\'eal, Qu\'ebec, Canada\label{addr18}
           \and
           Faculty of Physics, University of Warsaw, Warsaw, Poland\label{addr20}
           \and
           Theoretical Physics Department, Jozef Stefan Institute, Jamova cesta 39, 1000 Ljubljana, Slovenia\label{addr19a}
           \and
           Department of Physics and Astronomy, University of Alabama, Tuscaloosa, Alabama, USA\label{addr22}
           \and
           Physics Department, University of Regina, Regina, Saskatchewan, Canada\label{addr23}
           \and
           Department of Physics, University of British Columbia, Vancouver, British Columbia, Canada\label{addr24}
           \and
           Department of Physics and Astronomy, Tufts University, Medford, Massachusetts, USA\label{addr25}
           %\and
           %International Centre for Theoretical Physics, Trieste, Italy\label{addr26}
           \and
           Department of Physics, School of Applied Mathematical and Physical Sciences, National Technical University of Athens, Athens, Greece\label{addr27}
}

\date{Received: date / Accepted: date}

\maketitle

\begin{abstract}
Two Timepix3 hybrid pixel detectors located 1\,m from Interaction Point~8 (IP8) continuously monitored radiation levels and radiation-field composition during the 2018 Pb--Pb run at $\sqrt{s_{\mathrm{NN}}}=5.02$\,TeV. A novel machine-learning-based particle tracking algorithm was developed and validated in reference radiation fields before being applied to the IP8 environment. Using stopping-power ($dE/dx$) and particle-directionality distributions, we obtain a detailed characterization of the radiation field and identify distinct features within collision and non-collision periods. In addition, backprojection of reconstructed particle trajectories enables fill-by-fill measurements of the IP8 positions along the physics frame Cartesian unit axes and interaction-region width. We observe a 5\% reduction in the measured width coinciding with the reduction of bunch spacing from 100\,ns to 75\,ns, demonstrating the sensitivity of Timepix3-based radiation monitoring to changes in LHC beam conditions. High-$dE/dx$ signatures detected around IP8 are further classified against Standard-Model reference fields to identify potential highly ionizing Beyond Standard Model events.

\end{abstract}

\section{Introduction}
\label{intro}
MoEDAL (Monopoles and Exotics Detector at LHCb) is a dedicated particle physics experiment located in the LHCb Vertex Locator (VELO) cavern at Interaction Point 8 (IP8) of the Large Hadron Collider. Its purpose is to probe physics beyond the Standard Model, e.g., through direct detection of magnetic monopoles and other exotic particles which are seen as highly ionizing particles~\cite{MoEDAL:2014ttp,Pinfold_tech_report}. Typical candidates giving rise to such signatures include Dirac magnetic monopoles (MMs)~\cite{FAIRBAIRN20071,GouldMM,Patrizii2015,Mavromatos:2020gwk,Mitsou:2026zcf} and highly electrically charged objects (HECOs)~\cite{ATLAS_HECO,Mitsou:2024tyq,Altakach:2022hgn}. 

In MoEDAL, these particles are searched for via the background‑free detection of a penetrating particle with very large ionization losses, comparable to those of relativistic ions ($\beta \sim 1$) with large effective nuclear charge $Z$~\cite{Pinfold_2018,Pinfold_2019,MoEDAL2022hip}.
MoEDAL employs a unique and cost‑effective detection strategy based on large‑area stacks of Nuclear Track Detectors (NTDs) deployed around IP8, providing substantial solid‑angle coverage, together with trapping detectors designed to capture magnetically charged particles. Both detector systems are fully passive and provide a permanent, integrated record of the radiation environment. Using this approach, MoEDAL has set competitive exclusion limits on the production of magnetic monopoles and other stable massive particles at the LHC (see, e.g., Refs.~\cite{MoEDAL2022hip,MoEDAL_JHEP, MoEDAL_nature, MoEDAL_PhysRevLett,MoEDAL:2023ost}).

Towards the end of 2018, two Timepix3 detectors equipped with 500-\micron{} thick silicon sensors were installed. At that time, they were the only active detectors providing continuous measurements of the radiation levels (scaling with delivered luminosity~\cite{Bergmann_2025}) and characterizing the radiation field for benchmarking simulations and assessing the impact of Standard Model particle backgrounds. Timepix3 detectors visualize registered ionizing radiation events as traces that encode the particle arrival time (with a precision better than 2\,ns), the particle's specific energy loss per unit track length or stopping power, $dE/dx$, and the trajectory through the sensor. %This information is recorded both permanently and temporally resolved.

While trajectory reconstruction in high-energy physics experiments typically relies on \emph{``connecting dots''} across multiple layers of onion-like tracking detectors, we pursue a different strategy.
By employing relatively thick semiconductor sensors, particles incident at large angles with respect to the sensor normal leave elongated tracks. Combined with nanosecond-scale time stamping, these tracks provide depth information along the particle path, enabling a three-dimensional reconstruction analogous to that used in gaseous time-projection chambers (TPCs)~\cite{Bergmann_MOEDAL}.
While the concept was first introduced as a means to discriminate signal from background signatures in double-$\beta$ decay experiments~\cite{Filipenko_2014}, it was further refined in~\cite{Bergmann_2019,bergmann20173d} achieving extrapolation uncertainties of $\sim$$200\,\micron$ at a distance of $\sim$1\,m from the detector, and used, for example for reconstruction of the kinematics of antiproton annihilation~\cite{PACIFICO201612}. 

In the present work, previously developed methodology for single-layer particle tracking with Timepix3~\cite{Manek_2022} is further advanced through the integration of machine-learning techniques. These improvements enhance the stability and accuracy of the impact angle reconstruction and the assignment of $dE/dx$. The developed algorithms are benchmarked in radiation environments representative of both Standard Model (SM) and Beyond Standard Model (BSM) signatures as defined in the MoEDAL physics programme~\cite{MoEDAL:2014ttp}. The refined reconstruction methods are subsequently applied to data recorded at a distance of approximately 1.1\,m from IP8 during 2018 Pb--Pb collisions. We present a comprehensive characterization of the radiation environment, including the temporal evolution of radiation levels, particle $dE/dx$, and particle directionality during and outside collision periods (fills). Measured particle trajectories are backprojected onto the $xy$ and $xz$ planes of the physics coordinate system deriving fill-by-fill the IP8 position and widths along $x,y$ and $z$, the Cartesian unit axes, with an estimated best-case precision of $\sim$280\,\micron{}. Events which are found at high $dE/dx$ are examined in detail and classified by visual inspection. Signatures accompanied by visible $\delta$-rays are attributed to penetrating particles and therefore constitute a potential background to the search for BSM highly ionizing particles (HIPs).

\section{Materials and Methods}
\label{sec:timepix3}
\subsection{Timepix3}
Timepix3~\cite{poikela_timepix3_2014} are hybrid pixel detectors developed in the Medipix3 collaboration. A detector consists of a sensor connected through solder bonds to the readout ASIC. Both the ASIC and the sensor are segmented into a square matrix of $256 \times 256 $\,pixels at a pixel pitch of 55\,\micron. Each pixel allows for a simultaneous measurement of energy and time. The detectors were operated at a reverse bias voltage of 230\,V. 

Ionizing radiation interacting in the sensor creates charge carriers which induce currents at the pixel electrodes during their drift across the sensor. The signal induced in each pixel is then amplified and shaped in a charge sensitive preamplifier. For digitization the charge-sensitive-amplifier-output signals are compared with a globally adjustable threshold level (THL), which was set at 3\,keV. The energy left in the pixel can be determined from the time the signal is above the threshold, while the particle arrival time (ToA) is determined from the moment when the signal crosses the THL on its upwards slope. Using a 40\,MHz base clock with a 640\,MHz clock created locally, a time granularity of 1.56\,ns can be achieved. Throughout this work, Timepix3 were read out with the Katherine interface~\cite{burian_katherine_2017} and set to data-driven readout mode. In this mode only the pixel which is triggered by an interaction is read out, while all other pixel remain capable of registering hits. This provides dead-time free measurement up to a hit rate of 40\,MHits\,cm$^{-2}$\,s$^{-1}$. 

Per-pixel energy calibration is done with X-ray fluorescences and an \isotope[241]{Am} source as described in~\cite{burian_katherine_2017}. The high-energy response is approximated as a polynomial with parameters from Ref.~\cite{Mihai_2025}. The time-walk effect, which describes the time delay of low energy signals compared to concurrent higher energy ones, is corrected for with the methodology from Ref.~\cite{bergmann20173d}.

\subsection{Measurement in reference radiation fields}
Test beam data for methodology verification were acquired in measurements at the Danish Center for Particle Therapy (DCPT) in Aarhus, the Proton Synchrotron (PS) and the Super-Proton Synchrotron (SPS) at CERN. At these facilities, the detectors were irradiated with protons of energies in the range 100--250\,MeV, a relativistic beam of 10\,GeV/$c$ hadrons, a mixed fragmented ion beam created by 380\,GeV/$c$ Pb beam impact on a target, and the primary Pb beam. The device under test was rotated and tilted at defined angles. A description of typical experimental setups can be found in Refs.~\cite{Manek_2022,bergmann20173d,Bergmann_2019}.

\begin{figure}[tbp]
    \centering
    \includegraphics[trim = {0 0 0 0.65cm}, width=0.99\linewidth,clip]{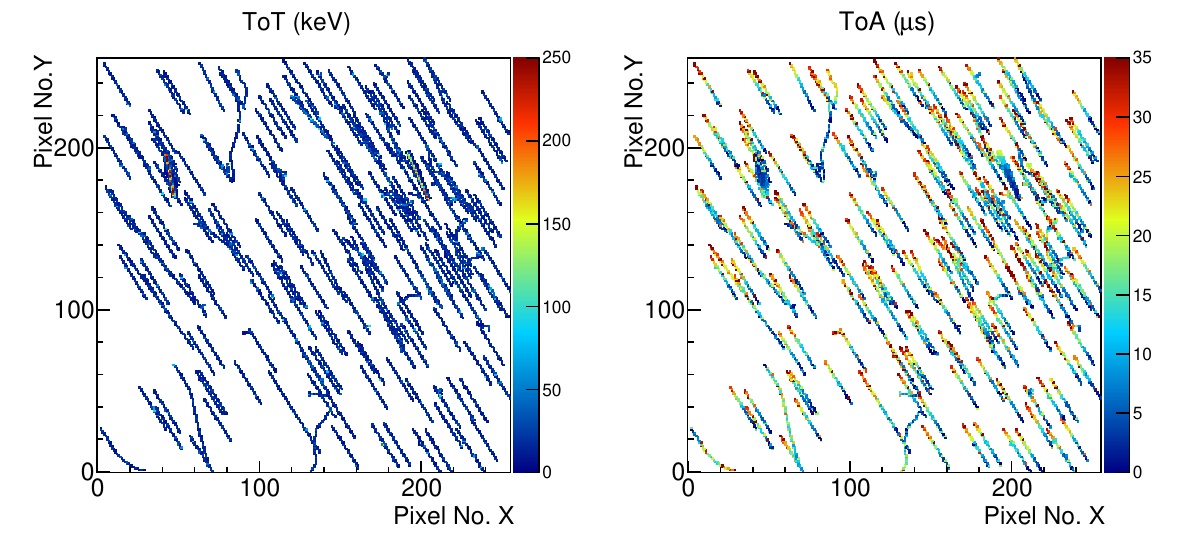}
    \caption{Pixelscreen composed of 200 tracks observed in the 10\,GeV/$c$ hadron beam at PS. (\textit{left}) The color-scale indicates the per-pixel measured energy (in keV); (\textit{right}) The relative time (in ns) within the cluster. The detector was placed at an azimuth angle $\varphi = 120^{\circ}$ and an elevation angle $\theta = 75^{\circ}$.}
    \label{fig:frame_pions}
\end{figure}

\begin{figure}[tbp]
    \centering
    \includegraphics[trim = {0 0 0 0.65cm}, width=0.99\linewidth,clip]{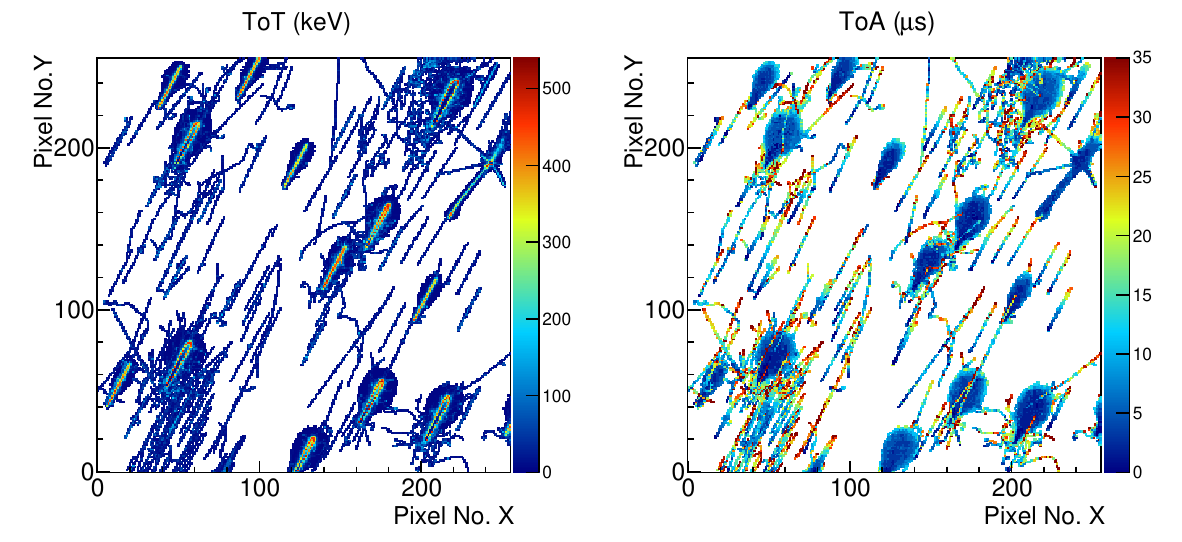}
    \caption{Pixelscreen composed of 100 tracks observed in the relativistic mixed ion beam at SPS. (\textit{left}) The color-scale indicates the per-pixel measured energy (in keV); (\textit{right}) The relative time (in ns) within the cluster. The detector was placed at an azimuth angle $\varphi = 60^{\circ}$ and an elevation angle $\theta = 75^{\circ}$.}
    \label{fig:frame_fragmentation}
\end{figure}

\begin{figure}[tbp]
    \centering
    \includegraphics[trim = {0 0 0 0.65cm}, width=0.99\linewidth,clip]{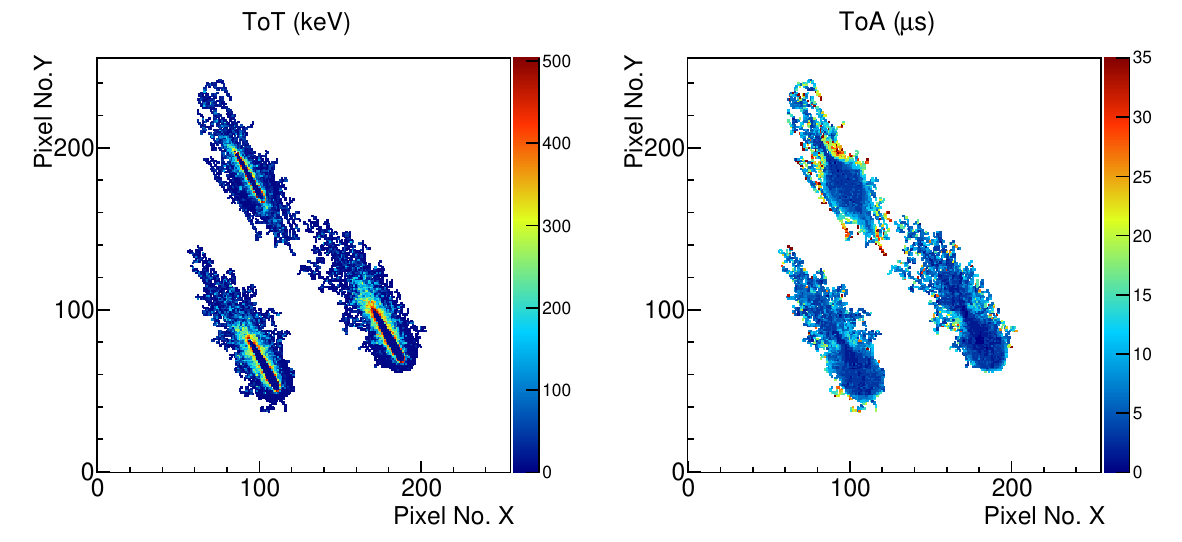}
    \caption{Pixelscreen composed of three Pb-ion extracted from the 380\,GeV/$c$-Pb beam data. (\textit{left}) The color-scale indicates the per-pixel measured energy (in keV); (\textit{right}) The relative time (in ns) within the cluster. The detector was placed at an azimuth angle $\varphi = -60^{\circ}$ and an elevation angle $\theta = 75^{\circ}$. An underestimation of the energy in the central pixels along the particle trajectory is visible (``volcano''-effect).}
    \label{fig:frame_pb}
\end{figure}

Figure~\ref{fig:frame_pions} shows a frame containing 200 randomly selected clusters recorded in the 10\,GeV/$c$ hadron beam at an elevation angle of $\theta = 75^{\circ}$ and an azimuth angle of $\varphi = 120^{\circ}$. Figure~\ref{fig:frame_fragmentation} illustrates a representative set of 100 tracks obtained in the fragmented-ion beam at $(\theta = 75^{\circ},\, \varphi = 60^{\circ})$. Figure~\ref{fig:frame_pb} presents the response to Pb ions at $(\theta = 75^{\circ},\, \varphi = 120^{\circ})$. The latter are extracted from the Pb-beam data set using highest-energy and cluster-size selection criteria. 
The left panels display the per-pixel energy measurements, while the right panels show the relative time within each cluster. As discussed in Refs.~\cite{bergmann20173d,Bergmann_2019,Smolyanskiy_2021}, the time information reflects the orientation of the particle trajectory within the sensor volume.

With increasing local energy deposition, the absolute time values within a cluster decrease while both the number of observable $\delta$-rays and the lateral width of the recorded signatures increases. High local energy deposition is further accompanied by a  ``halo'' of low-energy pixels surrounding the main track. The halo diameter increases with distance to the pixelated electrode. At very high input charge, an underestimation of the energy in the central pixels along the particle trajectory becomes apparent, known as the ``volcano'' effect~\cite{George_2018}.

\subsection{The MoEDAL-Timepix3 network in 2018}
\begin{figure}
    \centering
    \includegraphics[width=0.98\linewidth]{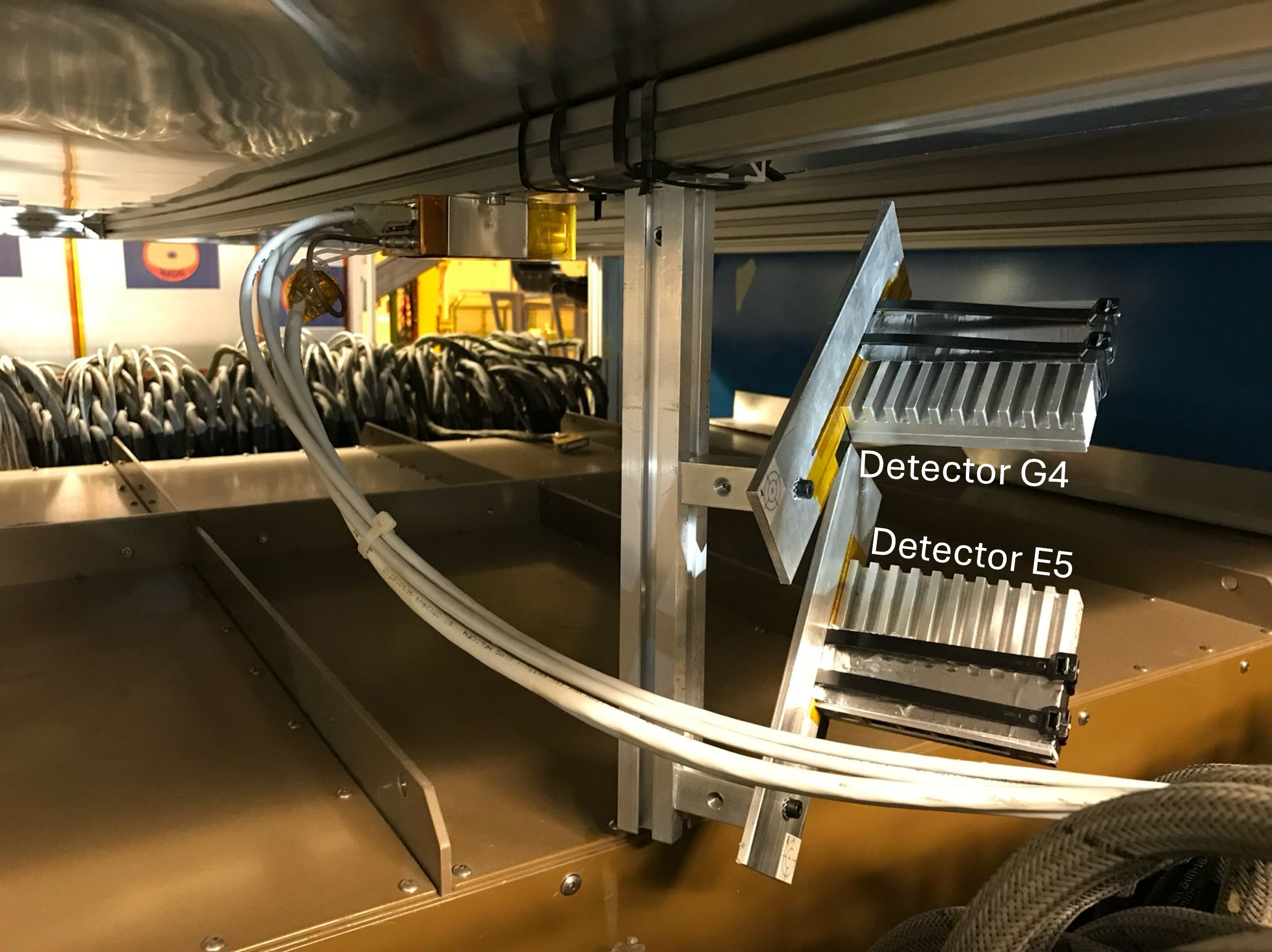}
    \caption{Photograph of the two Timepix3 detectors installed at a distance of $\sim$1\,m from IP8. The detectors are inclined and rotated within the laboratory frame so that particles from the IP create traces with extended shapes allowing for precise impact angle and stopping power determination with single-layer detectors.}
    \label{fig:image_installation}
\end{figure}

\begin{figure}[tbp]
\centering
\includegraphics[width=0.99\linewidth]{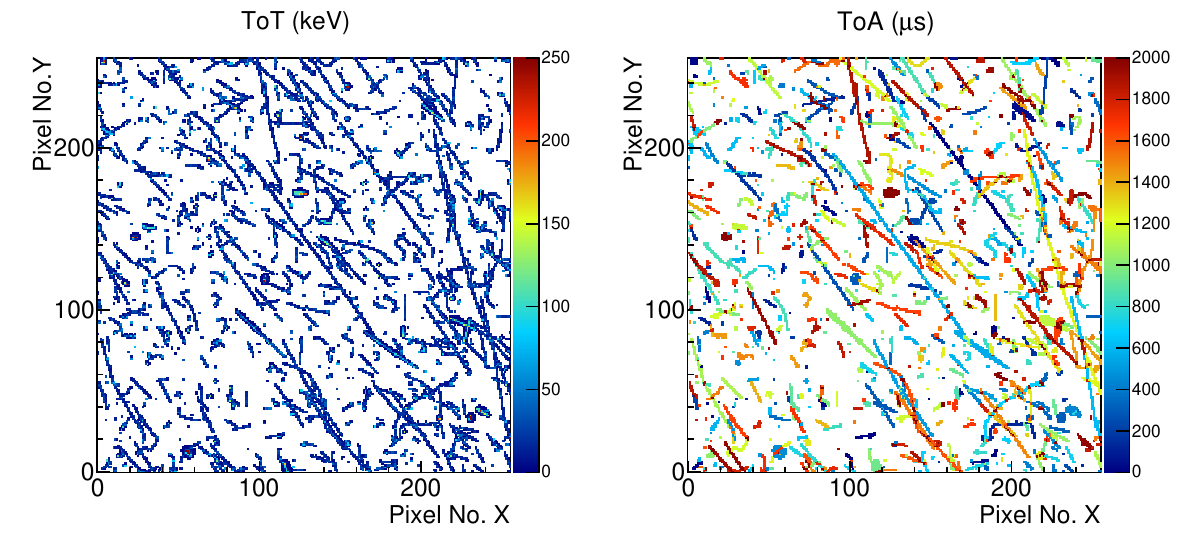}
\caption{Pixelscreen with the tracks detected within 2\,s during fill 7472 by detector E5; (\textit{left}) The color depicts the energy deposited in the pixels; (\textit{right}) The color indicates the relative time within the time window.}
\label{fig:snapshot}
\end{figure}

Two Timepix3 detectors with 500\,\micron{} thick silicon sensors were installed at a distance of approximately 1\,m from IP8 within the MoEDAL experiment at the locations summarized in Table~\ref{tab:positions} and shown in Fig.~\ref{fig:image_installation}. Both detectors were continuously taking data during ion physics in November and December 2018.  
\begin{table*}[tbp]
    \centering
    \begin{tabular}{l|c c c | c | c c c | }
    \toprule
    Chip ID & $x$ (cm) & $y$ (cm) & $z$ (cm) & $d_{\mathrm{IP8}}$ (cm) & $\vec{e_x}$ & $\vec{e_y}$ &$\vec{e_z}$ \\
    \midrule
    E5 &  -6.3 & 72.0 & 82.8 & 110.0  & $\begin{pmatrix} 0.324\\ -0.946 \\ 0.011 \end{pmatrix}$ & $\begin{pmatrix} -0.513\\ -0.166 \\ 0.842 \end{pmatrix}$ & $\begin{pmatrix} -0.795 \\ -0.278 \\ -0.539 \end{pmatrix}$ \\
    G4 & -5.2 & 72.5 & 92.3 & 117.5  &  $\begin{pmatrix} -0.324\\ 0.946 \\ -0.011 \end{pmatrix}$ & $\begin{pmatrix} 0.737 \\ 0.245 \\ -0.629 \end{pmatrix}$ & $\begin{pmatrix} -0.593 \\ -0.212 \\ -0.777 \end{pmatrix}$  \\
    \bottomrule
    \end{tabular}
    \caption{Overview of the detector locations and the Cartesian unit vectors of the detectors' axes in the physics coordinate system. Presented values are calculated from position measurements at either end of the detector housing. Each measurement provided the coordinates with a 2-mm precision at 1$\sigma$ confidence. This uncertainty serves as an indication of position determination accuracy; The uncertainties for measured quantities presented below are obtained from experimental data.}
    \label{tab:positions}
\end{table*}
Figure~\ref{fig:snapshot} shows a representative 2-second snapshot of the radiation environment measured with detector E5 during fill 7472. 

\section{Data analysis}
\subsection{Radiation field characterizations}
Agglomerations of temporally and spatially adjacent pixels are identified and grouped into clusters using a floating time window of 200\,ns and the 8-neighborhood condition. 

\begin{figure}[tbp]
\centering
\includegraphics[width=0.99\linewidth]{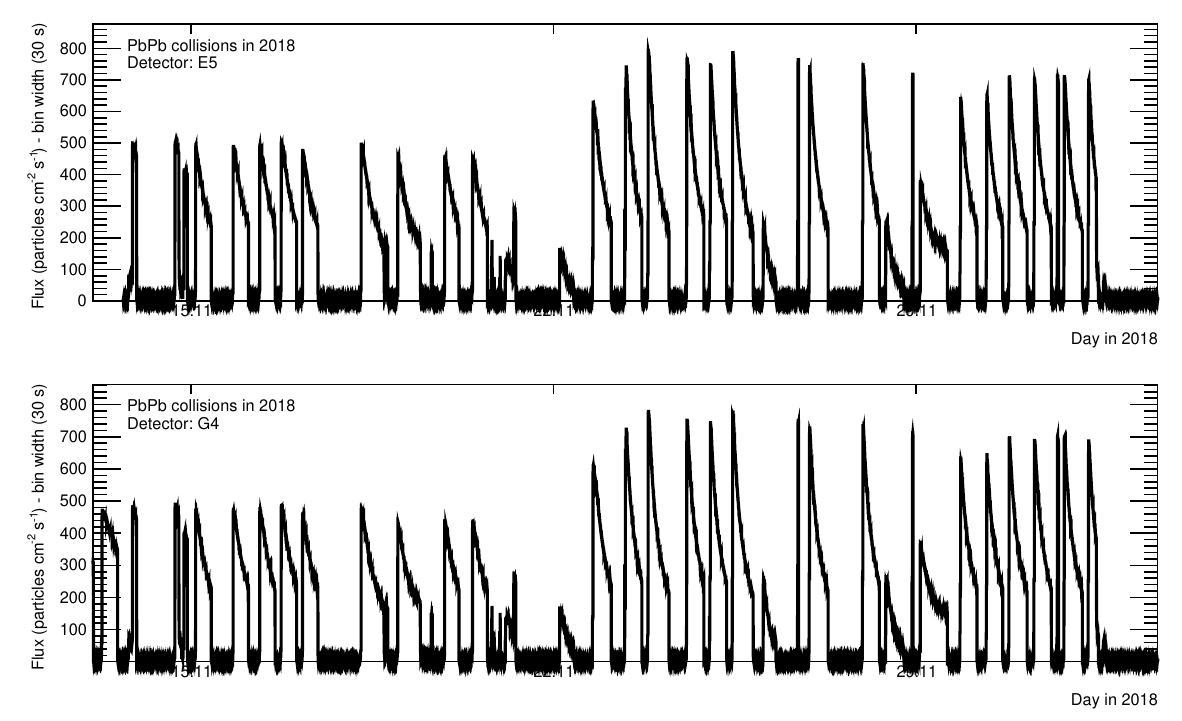}
\caption{Overview of the particle flux rates as a function of time (timeline) at a distance of $\sim$1\,m from IP8 during Pb--Pb-collision in 2018. These are measured with the installed detectors measuring trigger less and quasi-dead time free in a data-driven acquisition mode.}
\label{fig:timelines_entire_year}
\end{figure}

Each cluster is assumed to be the response of a single ionizing particle interacting in the sensor. Thus, sorting the cluster \textit{timestamps}, defined as the minimum time measured in a single pixel of the cluster, into 30\,s long bins, we obtain the particle flux. This is shown as function of time in Figure~\ref{fig:timelines_entire_year}. Collision periods, fills, are alternating with periods of low activity. Due to the inelastic beam-beam and beam-gas interactions the flux rate decays during the fills.

\begin{figure}[tbp]
\centering
\includegraphics[width=0.99\linewidth]{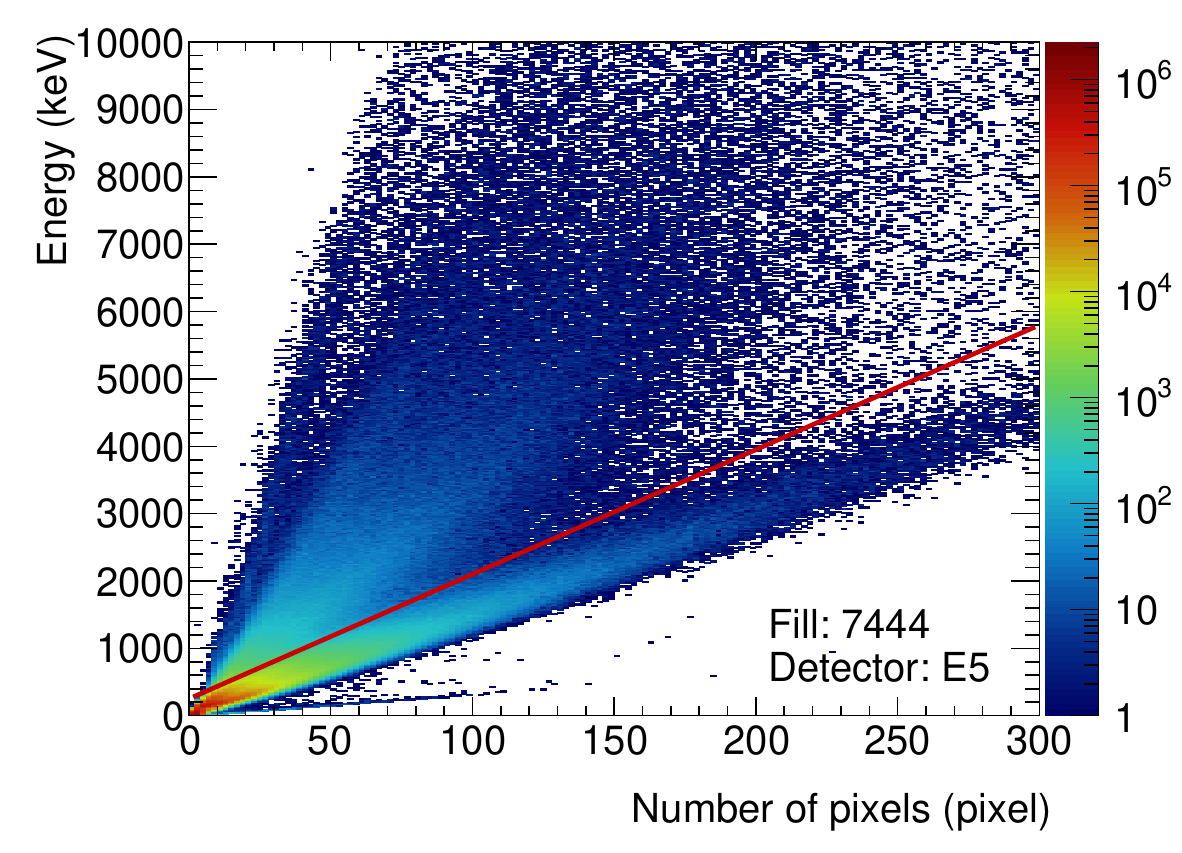}
\caption{Radiation field characterization during fill 7444 on 14 November 2018. Based on the scatter plot of the cluster energy versus the cluster size the data set is split into lowly ionizing (LIP) and highly ionizing particles (HIP). The splitting is indicated by the red line.}
\label{fig:scatter_lip_hip}
\end{figure}

We define the cluster \textit{energy} as the sum of the energy measurement in the pixels within the cluster $E_{\mathrm{dep}} = \sum_{i=1}^{N}E_{i}$ and the cluster \textit{size} as the number of pixels of the track. For basic radiation field characterization, similar to Ref.~\cite{Manek_2026}, the energy is shown versus the size for data taken during fill 7444 on 14 November 2018 in Fig.~\ref{fig:scatter_lip_hip}. In this data representation, the data set can be split into two categories using the line defined by $E = 18.5\,\mathrm{keV} \times N + 250\,\mathrm{keV} $: \textit{lowly ionizing particles} (LIPs), seen as clusters which are below the line, and \textit{highly ionizing particles} (HIPs), cluster signatures which are found above this line. 

As demonstrated in Section~\ref{sec:dEdX_reco}, the LIP category contains penetrating singly-charged particles, while the HIP category contains heavily ionizing fragments, slow protons, ions, and nuclear fragments. This experimental HIP classification should not be confused with hypothetical BSM highly ionizing particles, which are a subcategory and can be distinguished through their characteristic $dE/dx$. 

\subsection{Particle tracking algorithms}
The elevation angle defined with respect to the sensor normal $\theta$ is obtained using a random forest regressor trained with simulation and measured data.
It predicts the elevation angle based on the following features~\cite{Declan_Thesis}
\begin{itemize}
    \item The cluster size $N$;
    \item The envelope box dimensions $\Delta x$ and $\Delta y$, which are defined as the difference of the maximum and minimum $x$ and $y$-coordinates within the cluster, respectively: $\Delta x = x_{\mathrm{max}}- x_{\mathrm{min}}$ and $\Delta y = y_{\mathrm{max}}- y_{\mathrm{min}}$;
    \item The energy weighted standard deviations in $x$ and $y$;
    \item $\theta_{\mathrm{LLM}}$, which is the elevation angle calculated from the left-lowermost and right-uppermost pixels, which was the method showing best accuracy in previous work~\cite{Manek_2022}.
\end{itemize}
The regressor (scikit-learn's \texttt{RandomForestRegressor}~\cite{random_forest}) is trained using an 80/20 train--validation split, with validation performed on a held-out 20\% subsample. 30 estimators with a minimum split size of 3 are used achieving smooth and stable angular predictions.

The azimuth angle $\varphi$ is obtained from time-weighted average entry and exit points defined as 
\begin{align}
\langle x, y \rangle_{\mathrm{entry}} &= \frac{1}{T_{\mathrm{min}}} \sum_{i=1}^{N} ( t_{i} - t_{\mathrm{min}} ) (x_{i}, y_i)  \\
\langle x, y \rangle_{\mathrm{exit}} &= \frac{1}{T_{\mathrm{max}}} \sum_{i=1}^{N} ( t_{\mathrm{max}} - t_{i} ) (x_{i}, y_i)
\end{align}
with $T_{\mathrm{max}} = \sum_{i=1}^{N} (t_{\mathrm{max}} - t_i)$ and $T_{\mathrm{min}} = \sum_{i=1}^{N} (t_i - t_{\mathrm{min}})$, so that the azimuthal angle is given as 
\begin{equation}
\varphi = \tan^{-1} \left( \frac{\langle y_{\mathrm{exit}} \rangle - \langle y_{\mathrm{entry}} \rangle }{\langle x_{\mathrm{exit}} \rangle - \langle x_{\mathrm{entry}} \rangle } \right)
\end{equation}

The particle stopping power is calculated from the energy and the predicted angle $\theta$ as 
\begin{equation} 
    \frac{dE}{dx} = \frac{E_{\mathrm{dep}} \times \cos{\theta}}{t\,\rho_{\mathrm{silicon}}},
\end{equation} 
\noindent with the detector thickness $t=500$\,\micron{} and the silicon density $\rho_{\mathrm{silicon}} = 2.33$\,g\,cm$^{-3}$.
 
For HIPs the clusters are stripped to their skeleton using the relation
\begin{equation}
	E_{i}^{\mathrm{skeleton}} > a \times E_{\mathrm{max}} + b,
\end{equation}
\noindent with the empirically found parameters $a = 0.626$ and $b = -103.5$\,keV. The input features for angle prediction are then calculated from the skeleton track.

 In the directionality maps and stopping power distributions presented in the following sections, clusters with contact to the sensor edges are omitted and the angle range is restricted to $\theta \in [18^{\circ}, 86^{\circ}]$. For LIPs, analysis is further restricted to clusters with linearity $L \geq 0.9$ and cluster size $N > 5$. The \textit{linearity} is hereby determined as the ratio of the number of pixels with distance $\leq 1$\,pixel to the line defined by the two most-distant pixels, $N_{\rm on\,line}$, and the cluster size, $L = N_{\rm on\,line}/N$.
 
\subsection{Algorithm performance evaluated with reference data}
\subsubsection{Angle reconstruction}
\label{sec:angle_reco}
\begin{figure}[tbp]
    \centering
    \includegraphics[width=0.95\linewidth]{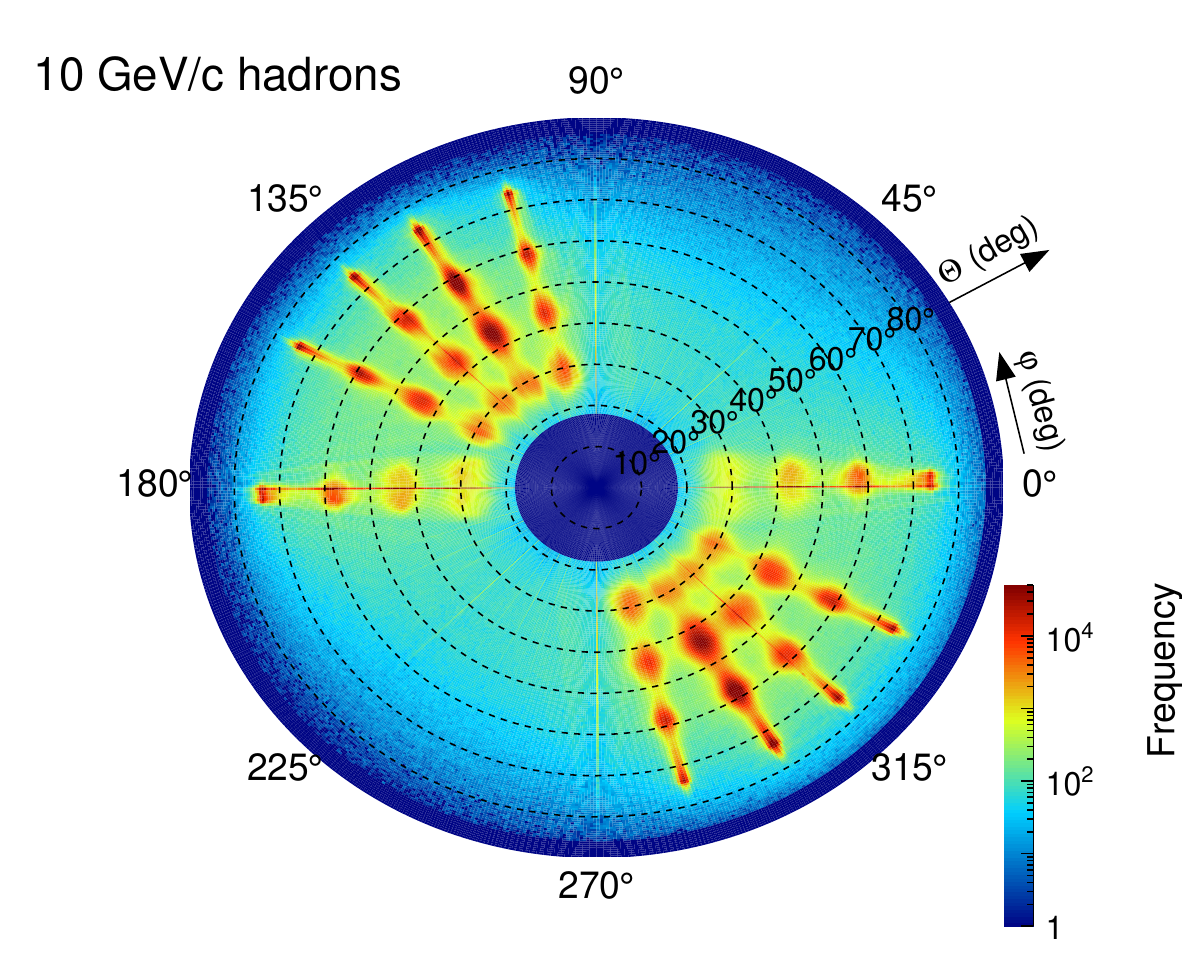}
    \caption{Results of the angle reconstruction methodology applied to data taken at PS in a 10\,GeV/$c$ hadron beam in the form of a directionality map in polar coordinates. The measured elevation angle $\theta$ is drawn as the radial coordinate; the measured azimuth angle $\varphi$ is shown on the polar axis. Data were taken at different discrete impact angles $\theta_{\textrm{set}} \in \{0^{\circ},30^{\circ},45^{\circ},60^{\circ},75^{\circ},90^{\circ}\}$ and $\varphi_{\textrm{set}} \in \{ 0^{\circ},-30^{\circ},-45^{\circ},-60^{\circ},-75^{\circ},105^{\circ},120^{\circ},135^{\circ},150^{\circ},180^{\circ}\}$.}
    \label{fig:angles_mip}
\end{figure}

Figure~\ref{fig:angles_mip} presents the results of the tracking algorithm applied to data collected at PS within the 10\,GeV/$c$ hadron beam. The detector was exposed at discrete elevation angles $$ \theta_{\textrm{set}} \in \{0^{\circ},30^{\circ},45^{\circ},60^{\circ},75^{\circ},90^{\circ}\} $$
obtained by rotating the device around the $y$-axis. 

Due to the applied data-selection cuts, no usable events remained from the measurements performed at $\theta_{\textrm{set}}= 0^{\circ}$ and $\theta_{\textrm{set}} = 90^{\circ}$. At each set elevation angle, the detector was further rotated around the $z$-axis to determine its response at different azimuth angles, 
$$\varphi_{\textrm{set}} \in \{0^{\circ},-30^{\circ},-45^{\circ},-60^{\circ},-75^{\circ}\}$$ 
and 
$$\varphi_{\textrm{set}} \in \{105^{\circ},120^{\circ},135^{\circ},150^{\circ},180^{\circ}\}.$$ 
In Figure~\ref{fig:angles_mip}, the reconstructed directions ($\varphi$,$\theta$) are presented in the form of a directionality map in polar coordinates with the measured elevation angle $\theta$ on the radial and the measured azimuth angle $\varphi$ on the polar axis.

\begin{figure}[tbp]
    \centering
    \includegraphics[width=0.9\linewidth]{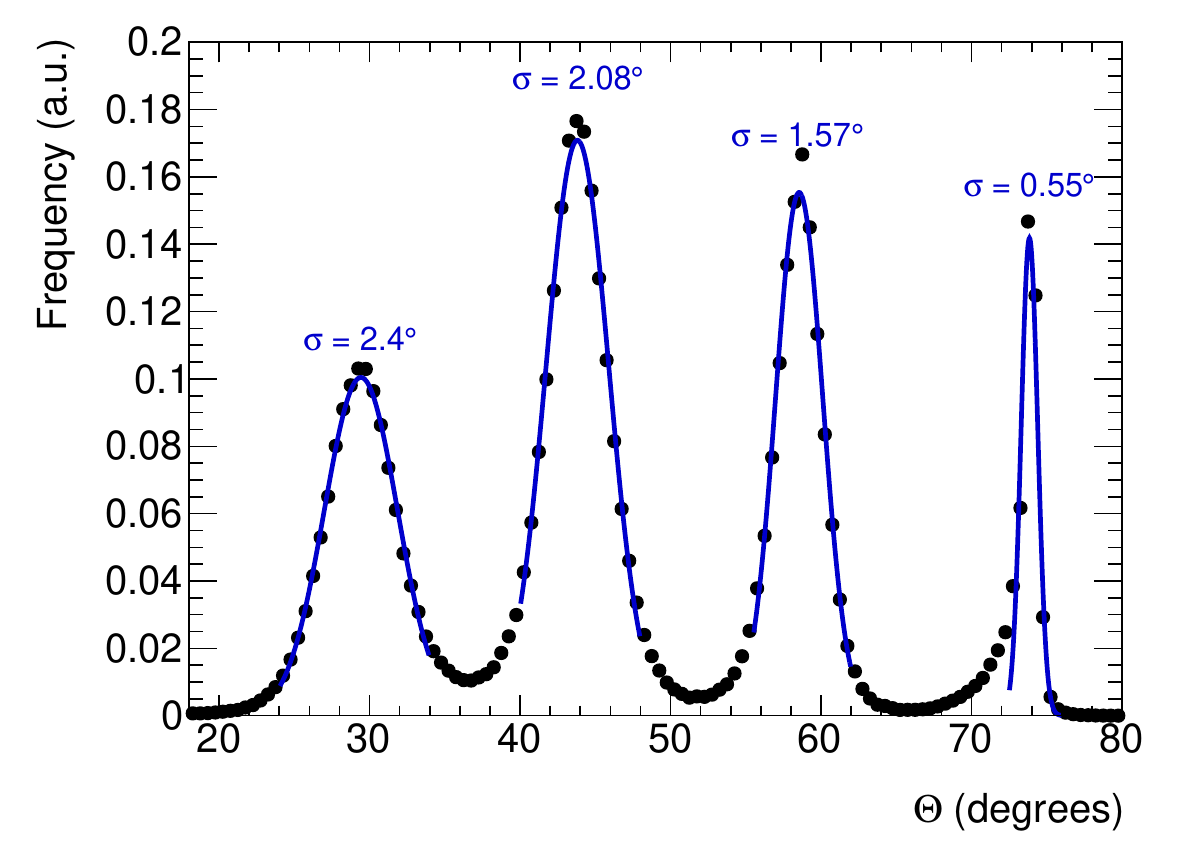}
    \caption{Overall spectrum of predicted $\theta$ angles. The peaks are fitted with Gaussian distributions to estimate the achievable resolution.}
    \label{fig:theta_res_mips}
\end{figure}

Figure~\ref{fig:theta_res_mips} shows the reconstructed elevation-angle $\theta$ distributions integrated over all studied azimuth angles. The individual peaks are fitted with Gaussian functions to determine the achievable elevation-angle resolution, which can be approximated by the second order polynomial 
\begin{equation}
\label{eq:res_theta}
    \sigma_{\theta}(\theta) = -0.0008\, \theta^2 + 0.041\,\theta + 1.846,
\end{equation}
improving from $\sigma_{\theta} = 2.4^{\circ}$ to $\sigma_{\theta} = 0.55^{\circ}$ at 30$^{\circ}$ and 75$^{\circ}$, respectively.

\begin{figure}[tbp]
    \centering
    \includegraphics[width=0.9\linewidth]{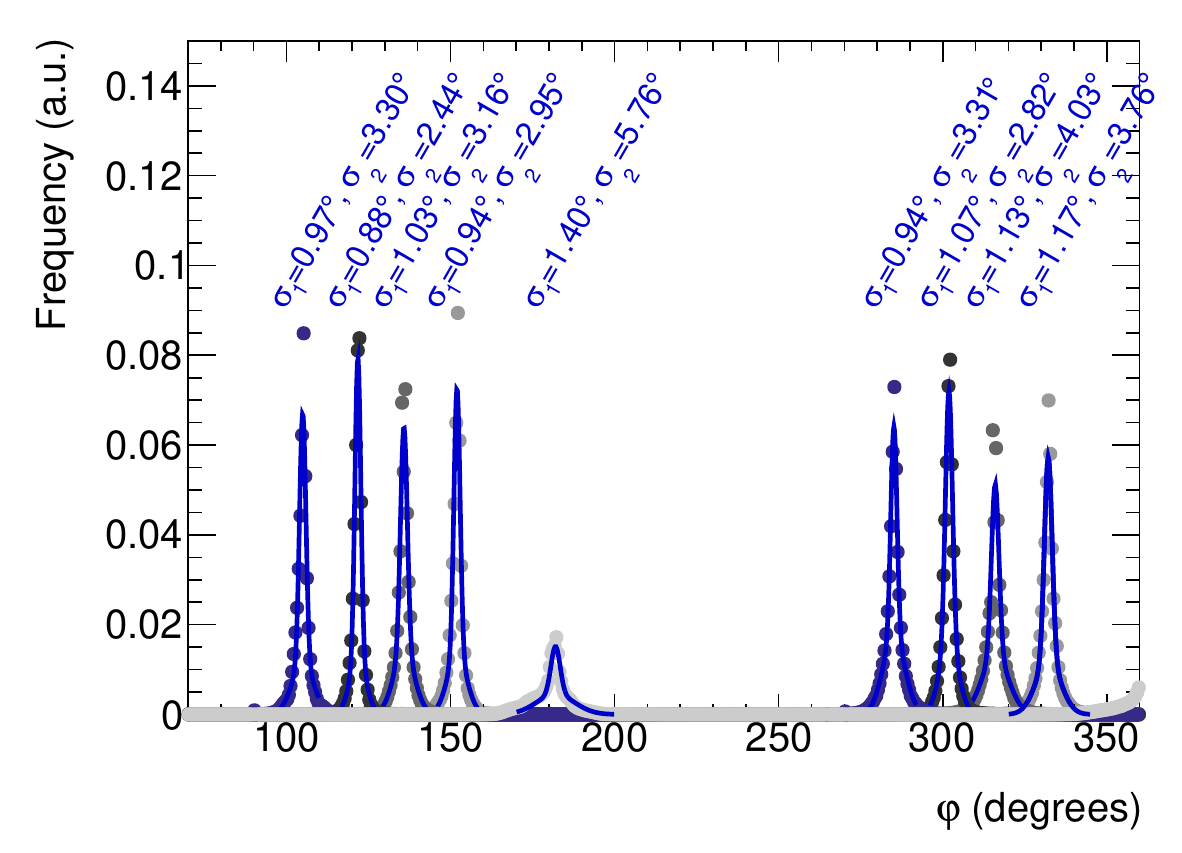}
    \caption{Spectrum of predicted $\varphi$ angles. The peaks are fitted with double-Gaussian distributions. The smaller of the Gaussian widths is interpreted as the achievable resolution. An overall resolution of $\langle \sigma_{\varphi} \rangle = 1.02^{\circ}$ is found.}
    \label{fig:phi_res_mips}
\end{figure}

Correspondingly, the azimuth‑angle reconstruction performance is determined in Figure~\ref{fig:phi_res_mips}. The measured $\varphi$ distributions are best described by double‑Gaussian functions whereby the narrower component is interpreted as the azimuth‑angle resolution. Averaged over all measured angles, an azimuth resolution of $\langle \sigma_\varphi \rangle = 1.02^\circ$ is found.

Overall, presented results can be regarded as a good estimate of the single-layer angular reconstruction capability while beam divergence and multiple Coulomb scattering should be considered as systematic limiting factors under the present experimental conditions.

\subsubsection{dE/dx spectroscopy and ion species separation}
\label{sec:dEdX_reco}
\begin{figure}[tbp]
    \centering
    \includegraphics[width=0.99\linewidth]{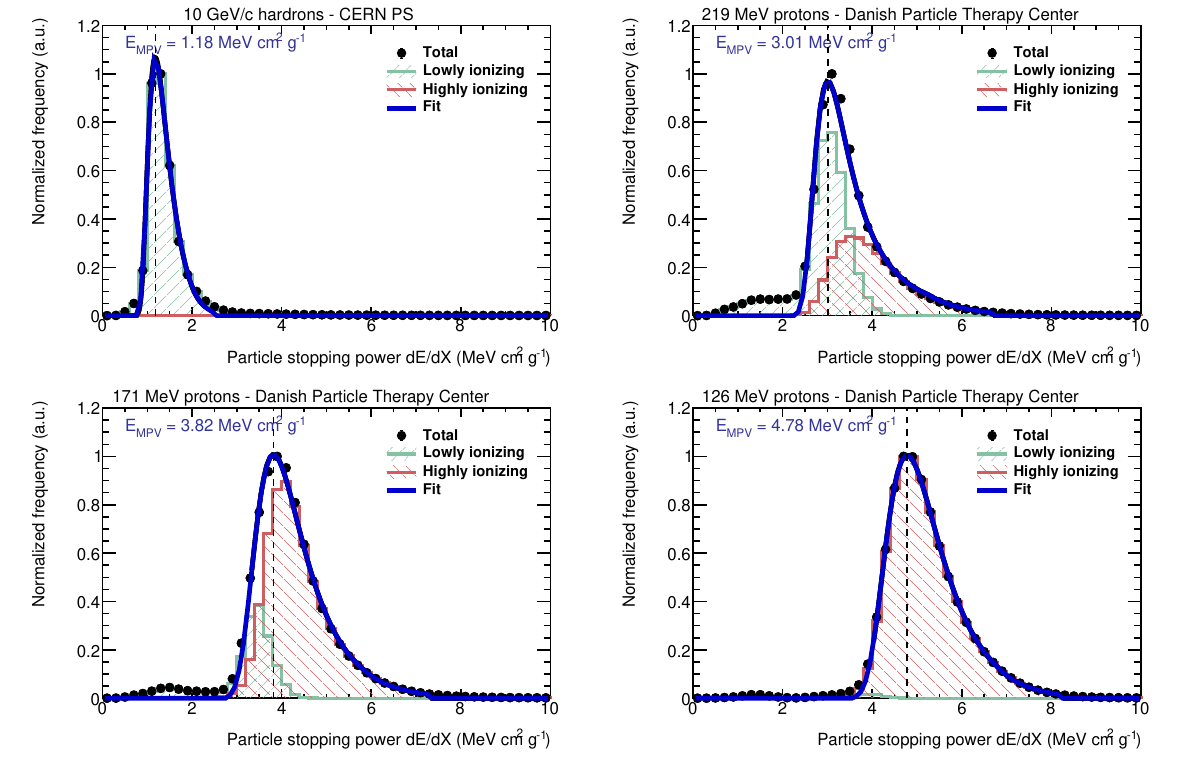}
    \caption{Measured $dE/dx$ spectra obtained in a 10-GeV/$c$ hadron beam and proton beams of 219\,MeV, 171\,MeV and 126\,MeV. The spectra are fitted with Vavilov distributions; the most-probable $dE/dx$ are indicated by dashed lines. The shaded green and red regions indicate the amount of particles classified as lowly and highly ionizing, respectively.}
    \label{fig:pions_dedx}
\end{figure}

\begin{figure}[tbp]
    \centering
    \includegraphics[width=0.49\linewidth]{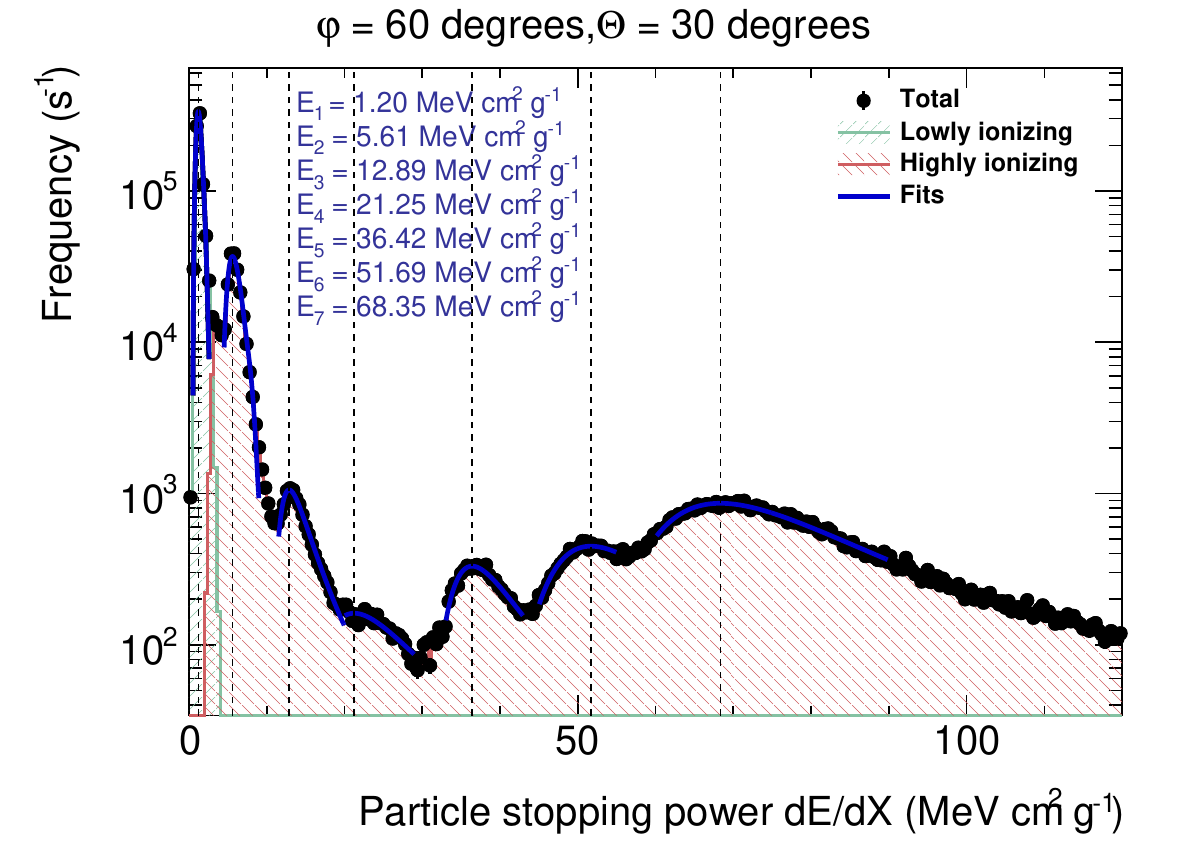}
    \includegraphics[width=0.49\linewidth]{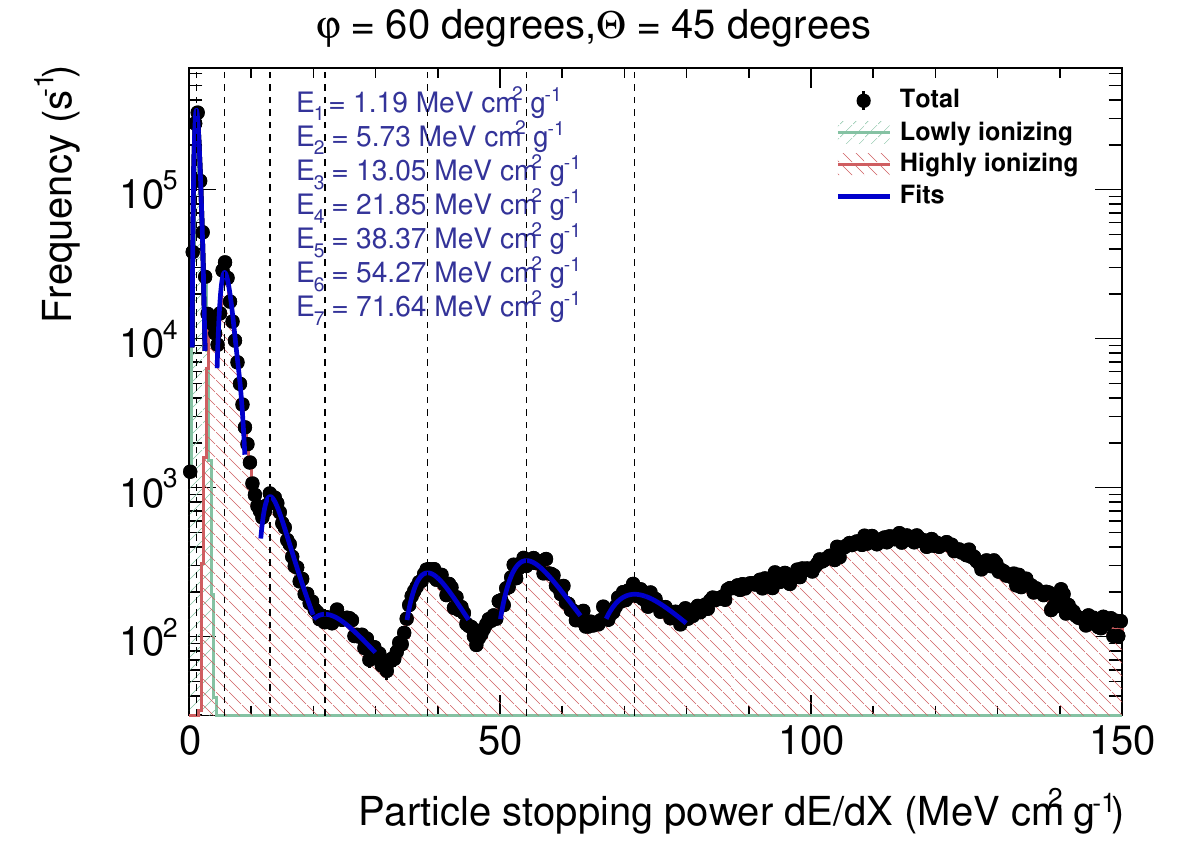}
    \includegraphics[width=0.49\linewidth]{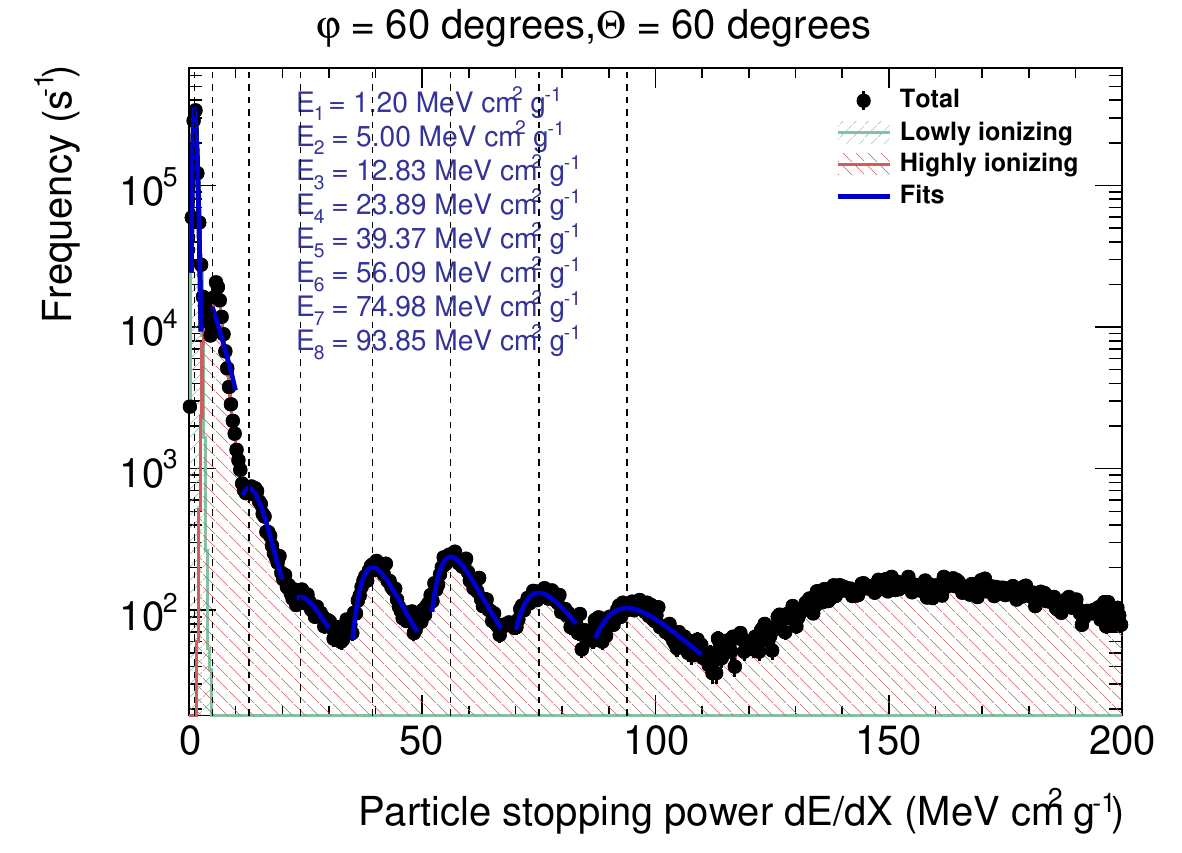}
    \includegraphics[width=0.49\linewidth]{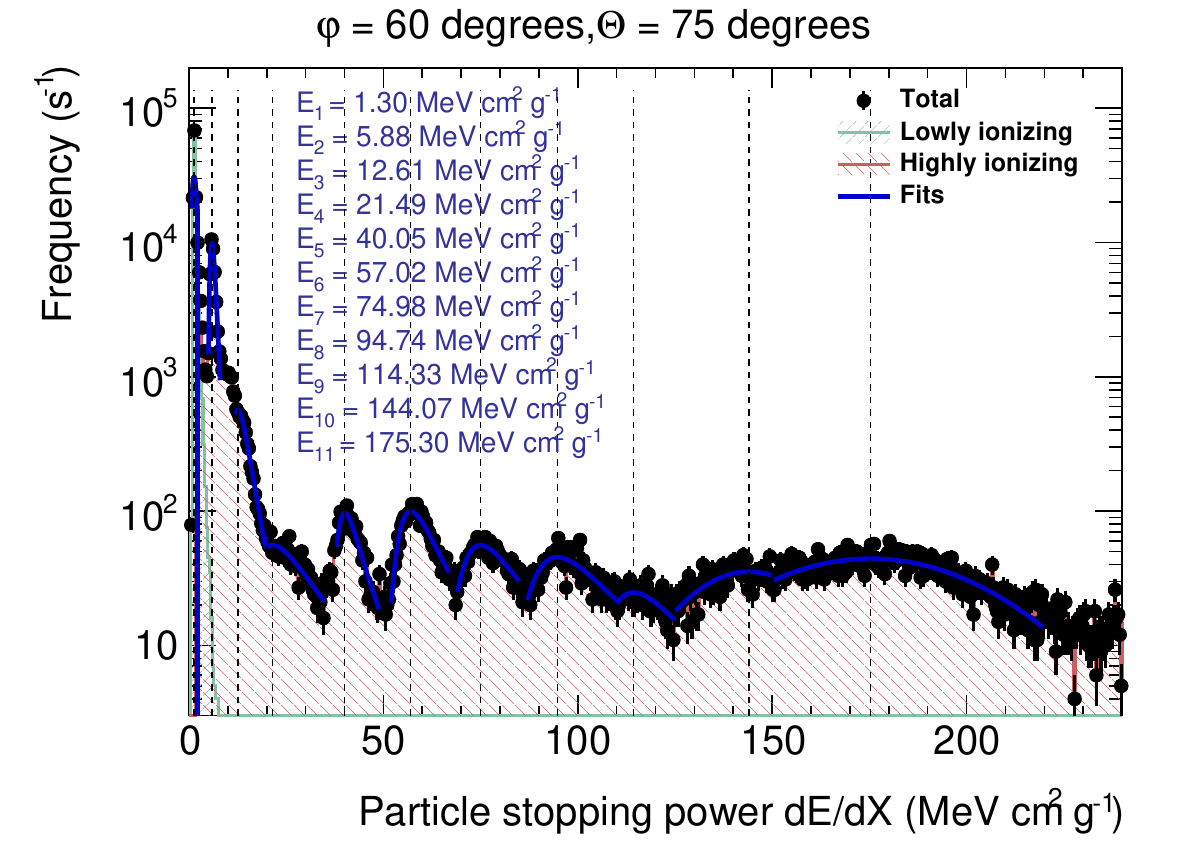}
    \caption{Measured $dE/dx$ spectra obtained in a mixed relativistic ion beam at different elevation angles $\theta$, integrated over different azimuthal angles. The spectra are fitted with Vavilov and Landau distributions for $Z \leq 2$ and $Z > 2$, respectively; the most‑probable $dE/dx$ values from the fit are indicated by dashed lines. The shaded green and red regions represent the fractions of particles classified as lowly and highly ionizing, respectively.}
    \label{fig:mixed_ion_beam_dedx}
\end{figure}

\begin{figure}[tbp]
    \centering
    \includegraphics[width=0.49\linewidth]{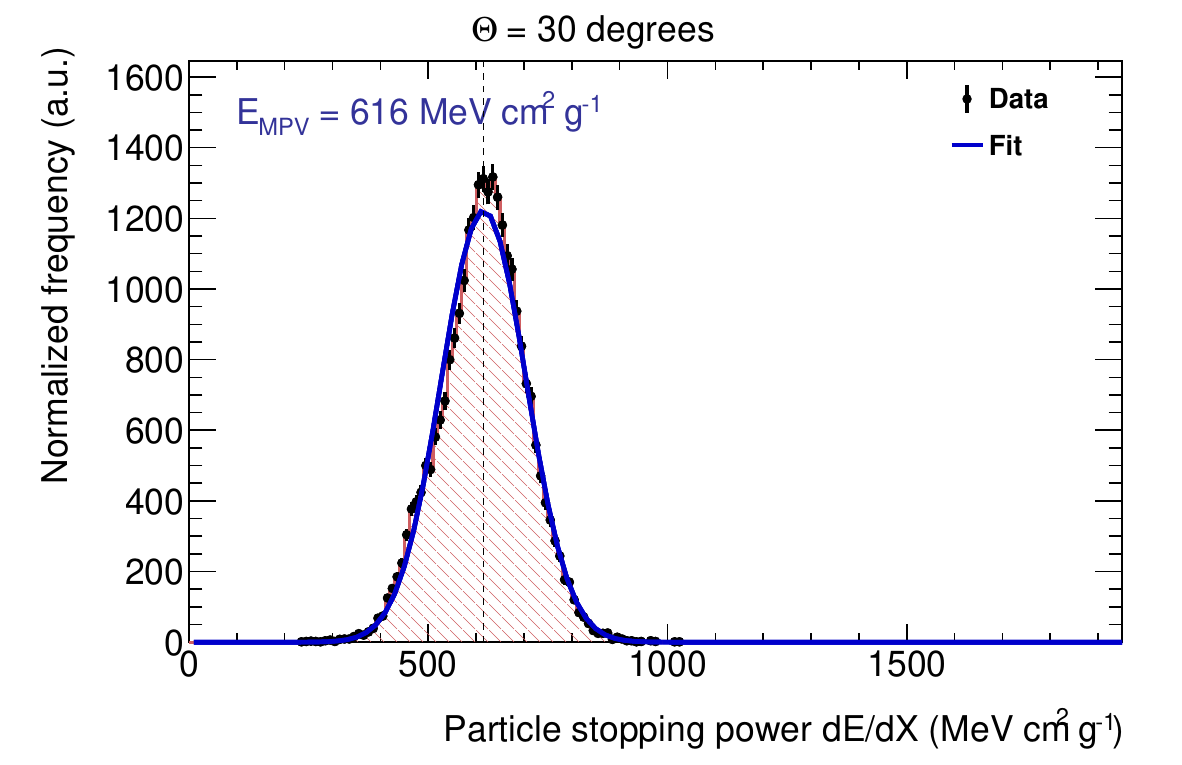}
    \includegraphics[width=0.49\linewidth]{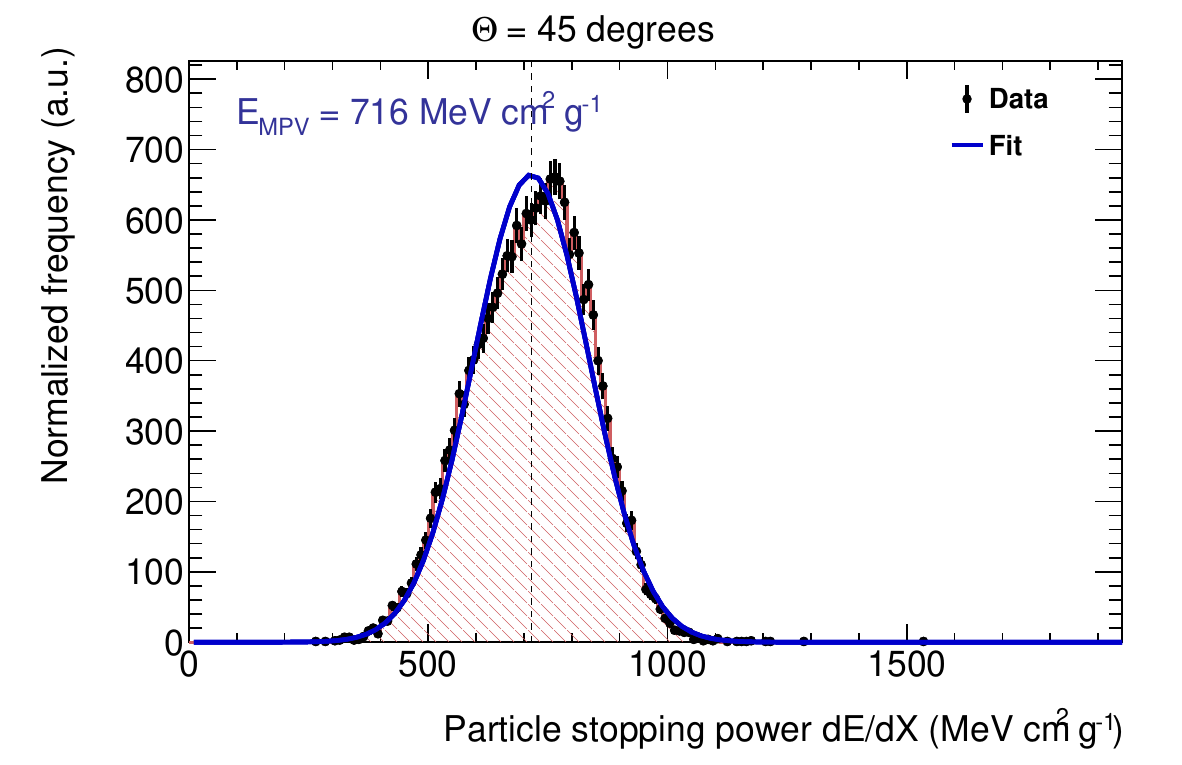}
    \includegraphics[width=0.49\linewidth]{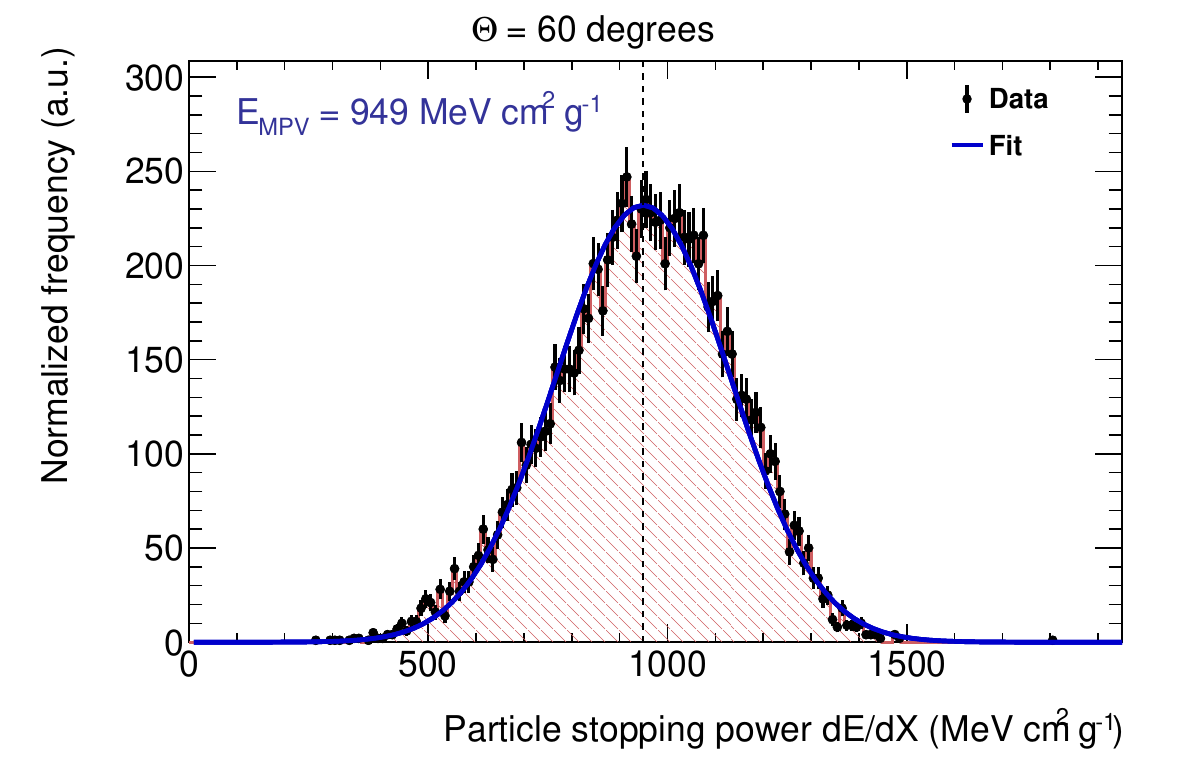}
    \includegraphics[width=0.49\linewidth]{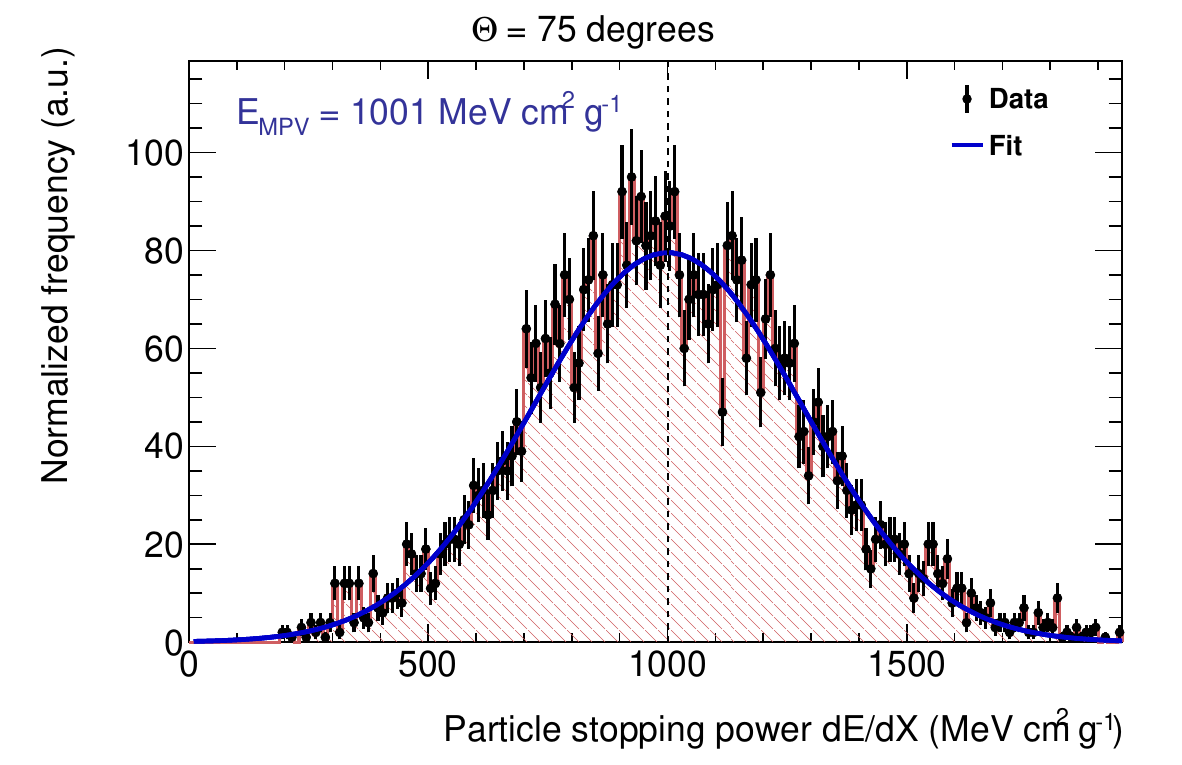}
    \caption{Measured $dE/dx$ spectra obtained in a 380\,GeV/$c$ Pb beam at different elevation angles $\theta$, integrated over different azimuthal angles. The observed peaks are fitted with Gaussian curves to determine the most probable energy loss; the found values are indicated by dashed lines.}
    \label{fig:pb_beam_dedx}
\end{figure}

Figures~\ref{fig:pions_dedx}--\ref{fig:pb_beam_dedx} present $dE/dx$ spectra obtained in ionizing particle beams. Green and red shaded regions indicate the classification of particles as lowly and highly ionizing based on the above-defined cut, respectively. The measured distributions are fitted with Vavilov, Landau and Gaussian functions to extract the most probable value (MPV) of the specific energy loss per unit track length, $(dE/dx)_{\mathrm{MPV}}$.

Figure~\ref{fig:pions_dedx} shows the $dE/dx$ spectra obtained in the 10\,GeV/$c$ hadron beam and in proton beams of 219\,MeV, 171\,MeV and 126\,MeV. As expected, decreasing particle momentum leads to an increase in $(dE/dx)_{\mathrm{MPV}}$, resulting in a progressively larger fraction of particles being classified as highly ionizing. At a proton energy of 219\,MeV, the particle classification is approximately evenly split between the lowly and highly ionizing categories. At 171\,MeV only a small fraction of tracks registered as lowly ionizing remains. At 126\,MeV all observed tracks are recognized as highly ionizing.

Figure~\ref{fig:mixed_ion_beam_dedx} shows the energy-loss spectra measured in the mixed
relativistic ion beam produced by a $p/Z = 380$\,GeV/$c$ Pb beam impinging on a target,
followed by a momentum selection of $A/Z = 2.2$.
Each observed peak in the $dE/dx$ spectra corresponds to a projectile of distinct charge
number~$z$. 

The ion-resolving power is determined by the energy resolution and limited by energy saturation at high input charge. The latter appears later at higher impact angle with respect to the sensor normal since the track length within a single pixel reduces. As a consequence with increasing elevation angle the number of resolved ion species increases from 7 to 11 ion species at 30$^\circ$ and 75$^\circ$, respectively. At all angles, the LIP classification indicated by the green shaded area selects purely particles of $Z=1$.

Figure~\ref{fig:pb_beam_dedx} presents the $dE/dx$ spectra of Pb signatures recorded in a relativistic Pb beam of 380\,GeV/$c$ at various elevation angles. Due to the per-pixel saturation, the measured distributions broaden and the $dE/dx_{\mathrm{MPV}}$ is systematically underestimated.

\begin{figure}[tbp]
    \centering
    \includegraphics[width=0.99\linewidth]{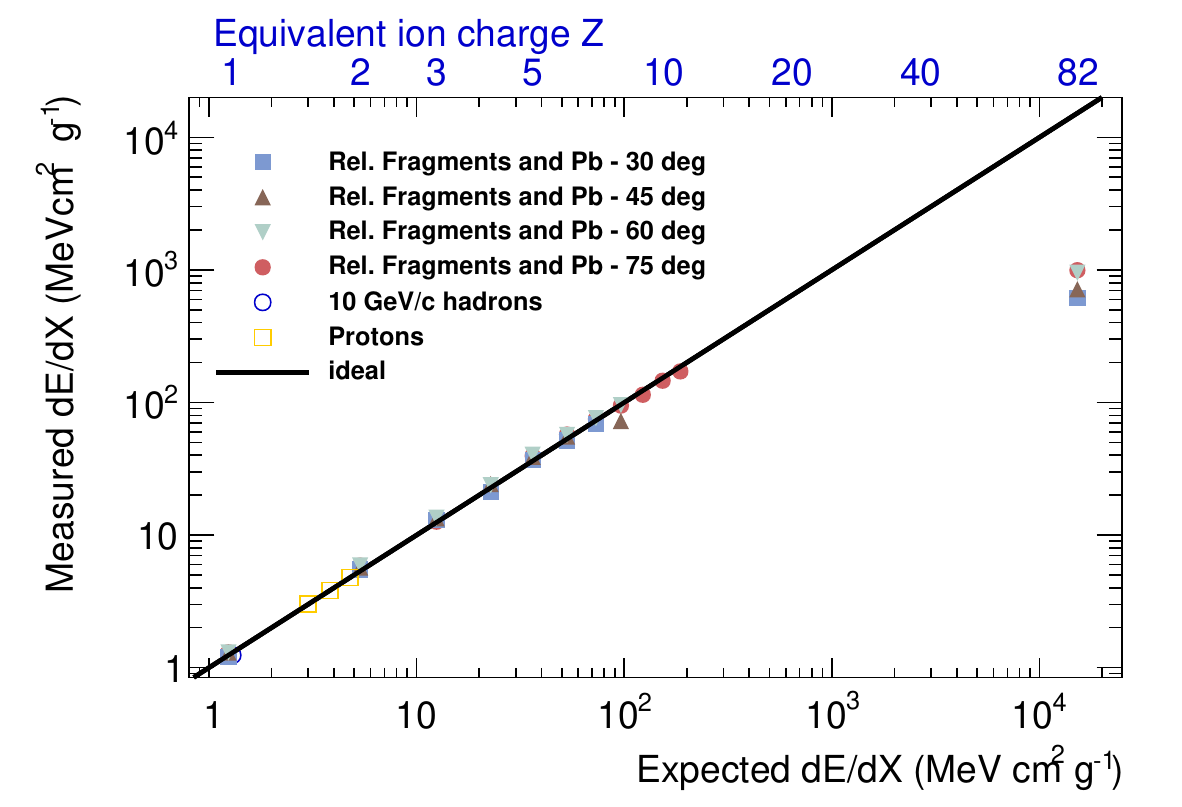}
    \caption{Linearity of the $dE/dx$ measurement with Timepix3: $(dE/dx)_{\mathrm{MPV}}$ versus $(dE/dx)$ calculated according to Eq.~\ref{eq:landau_mpv}. See text for details.}
    \label{fig:dEdX_vs_Z}
\end{figure}

The $dE/dx$ spectroscopy and relativistic ion-resolving capability are summarized in Fig.~\ref{fig:dEdX_vs_Z}, which compares the measured $dE/dx_{\mathrm{MPV}}$ with the expected energy loss of the corresponding ion in the silicon sensors calculated according to the Landau--Vavilov approximation~\cite{ParticleDataGroup:2020ssz,Vavilov:1957zz} as
\begin{align}
	\Delta_p &= \xi \left[ \ln\frac{2 m_e c^2 \beta^2\gamma^2}{I}
	+ \ln\frac{\xi}{I} + j - \beta^2 - \delta(\beta\gamma) \right],
	\label{eq:landau_mpv} \\
	\xi &= \frac{K}{2} \left\langle \frac{Z}{A} \right\rangle \frac{z^2}{\beta^2}\, x ,
\end{align}
\noindent where $K = 4\pi N_A r_e^2 m_e c^2 = 0.307075$~MeV\,mol$^{-1}$\,cm$^2$, $m_e c^2 = 0.511$~MeV and $j = 0.200$. For silicon, $\langle Z/A \rangle = 0.49848$, the mean excitation energy is $I = 173$~eV and the density is $\rho = 2.329$~g\,cm$^{-3}$, so that the $500~\mu$m sensor corresponds to $x = 0.1165$~g\,cm$^{-2}$.
The density-effect correction $\delta(\beta\gamma)$ was evaluated with the Sternheimer parametrisation~\cite{Sternheimer:1984} with $\bar{C} = 4.4355$, $X_0 = 0.2015$, $X_1 = 2.8716$, $a = 0.14921$, $k = 3.2546$, $\delta_0 = 0.14$.

\subsection{Discussion: Methodology transfer to the MoEDAL case}
The response characterization presented in this work demonstrates that Timepix3 detectors installed within MoEDAL can serve several complementary purposes. First, they provide a means of characterizing the SM radiation environment, enabling the identification of background signatures that may contribute to the formation of shallow etch pits in passive nuclear track detectors (NTDs) decreasing the NTD's microscopic structure over time. Such measurements also provide valuable input for the validation and benchmarking of radiation-field simulations. Furthermore, owing to their capability to detect penetrating ionizing particles traversing the sensor with essentially 100\% efficiency, Timepix3 detectors can contribute to searches for beyond-the-Standard-Model (BSM) highly ionizing particles (HIPs), albeit with a limited acceptance arising from their negligible solid-angle coverage.

\subsubsection{Interpretation of observed signatures for radiation-field characterization and simulation benchmarking} 
The methodology presented above enables the separation of particles into LIPs and HIPs. In the present context, LIPs correspond to singly charged relativistic particles with kinetic energies above approximately 220\,MeV. The HIP category comprises penetrating particles with charge $Z \geq 2$, as well as nuclear fragments and particles that stop within the sensor volume. In the stopping-power spectrum, the transition between the LIP and HIP populations occurs at approximately 3\,MeV\,cm$^{2}$\,g$^{-1}$. This value can be compared with the threshold of 87\,keV deposited in a 55\,\micron{} silicon sensor, corresponding to 6.7\,MeV\,cm$^{2}$\,g$^{-1}$, used in~\cite{Heijne_2022} for the validation of ATLAS radiation-background simulations against Medipix measurements~\cite{BALLABRIGA2020106271}. The Timepix3 detector response characterized in this work therefore provides a framework for interpreting measurements performed within MoEDAL and enables direct comparisons between experimental data and simulations through response folding.

\subsubsection{Signatures for BSM HIP searches}
\label{sec:theory_hip}
Searches for BSM HIPs typically target signatures consistent with penetrating particles carrying a large effective electric charge $Z$. The minimum charge considered depends on the specific analysis: typical thresholds reported in the literature are $|Z| > 10$, as adopted in the MoEDAL Run-1 and Run-2 analyses~\cite{MoEDAL2022hip,MoEDAL2025HIP}, and $|Z| > 20$, as used by ATLAS in Run-1 and Run-2~\cite{ATLASRun1HIP,ATLAS2020HECO,ATLAS2023HIP}. Published upper limits extend to $|Z| = 180$ for highly electrically charged objects (HECOs) in the MoEDAL Run-1 analysis~\cite{MoEDAL2022hip}, and to $|Z| = 400$ for HECOs as well as $10\,g_D$ for magnetic monopoles in the full MoEDAL Run-2 dataset~\cite{MoEDAL2025HIP}.

Saturation of the per-pixel energy measurement limits the spectroscopic capability of Timepix3 at such extreme ionization levels. Nevertheless, the measured $dE/dx$ response provides clear charge separation for relativistic ions up to approximately $Z = 7$ across the full range of investigated incidence angles, with the separation power improving towards grazing incidence. Above this value the measurement becomes integral rather than spectroscopic. Above this value the measurement becomes integral rather than spectroscopic: a $dE/dx$ threshold, selected according to the expected angle range, corresponds to a lower bound $Z_{\mathrm{threshold}}$ on the effective charge and yields a candidate list of events with $Z > Z_{\mathrm{threshold}}$.

 %and a $dE/dx$ threshold, selected based on expected angle range, allows to define a candidate list of events with $Z > Z_{\mathrm{threshold}}$, where $Z_{\mathrm{threshold}}$ is the effective charge corresponding to that threshold. %corresponding to a lower bound $Z_{\mathrm{threshold}}$ on effective charge,
%a threshold on $dE/dx$ yields the integral number of particles above a given charge.

\begin{figure}[tbp]
	\centering
	\subfigure[]{\adjincludegraphics[clip,width=0.32\linewidth,page=1,trim=0 0 {0.6666\width} 0]{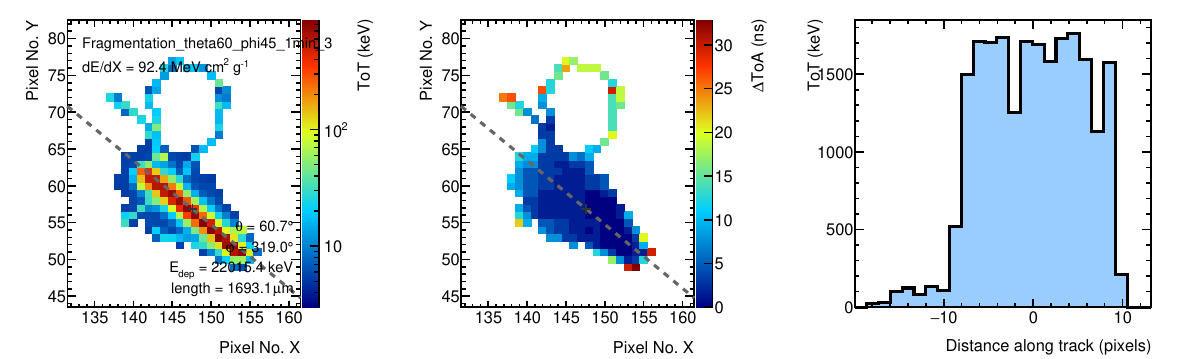}}
	\subfigure[]{\adjincludegraphics[clip,width=0.32\linewidth,page=2,trim=0 0 {0.6666\width} 0]{frag_theta60_phi45_dedx80-150_layer2_high_dedx_sel.pdf}}
	\subfigure[]{\adjincludegraphics[clip,width=0.32\linewidth,page=3,trim=0 0 {0.6666\width} 0]{frag_theta60_phi45_dedx80-150_layer2_high_dedx_sel.pdf}}
	\subfigure[]{\adjincludegraphics[clip,width=0.32\linewidth,page=4,trim=0 0 {0.6666\width} 0]{frag_theta60_phi45_dedx80-150_layer2_high_dedx_sel.pdf}}
	\subfigure[]{\adjincludegraphics[clip,width=0.32\linewidth,page=5,trim=0 0 {0.6666\width} 0]{frag_theta60_phi45_dedx80-150_layer2_high_dedx_sel.pdf}}
	\subfigure[]{\adjincludegraphics[clip,width=0.32\linewidth,page=6,trim=0 0 {0.6666\width} 0]{frag_theta60_phi45_dedx80-150_layer2_high_dedx_sel.pdf}}
	\caption{Representative ion tracks with $dE/dx \in [80, 120]$\,MeV\,cm$^{2}$\,g$^{-1}$ from the measurement at $\theta = 60^{\circ}$ and $\varphi = 45^{\circ}$. All tracks are accompanied by well-discernible $\delta$-rays.} 
	\label{fig:ref_tracks_dedx}
\end{figure}

The $dE/dx$ measurement alone is, however, not sufficient to determine the particle charge. Since a slow particle of low charge can mimic the energy deposition of a relativistic highly ionizing one, an additional requirement is imposed: the track must be accompanied by $\delta$-electrons. Figure~\ref{fig:ref_tracks_dedx} shows representative ion tracks with $dE/dx$ between 80 and 120\,MeV\,cm$^{2}$\,g$^{-1}$, corresponding to the highest $dE/dx$ particles observed around IP8, selected from the test beam measurements. Most penetrating relativistic ions are accompanied by long, clearly discernible $\delta$-rays; a visual inspection of 1000 randomly selected tracks across the investigated angular range identified only about 10 events ($\sim$1\%) without a pronounced $\delta$-ray signal.

Taking these instrumental limitations and the expected impact angle range into account, the analysis in Sec.~\ref{sec:highdedx} applies a lower threshold of $dE/dx = 80$\,MeV\,cm$^{2}$\,g$^{-1}$, corresponding to $Z_{\mathrm{threshold}} \approx 7$, and classifies the signatures observed above it, with the aim of identifying penetrating particles with clearly visible $\delta$-electron signals.

%Despite these limitations, the real-time readout and tracking capability of Timepix3 allows prompt candidate identification, and could trigger the early retrieval and subsequent analysis of the NTD lying along the predicted particle trajectory.

\section{Results}
\label{sec:results}
\subsection{Time-resolved radiation field characterization at IP8}
\begin{figure}[tbp]
	\centering
	\includegraphics[width=0.99\linewidth]{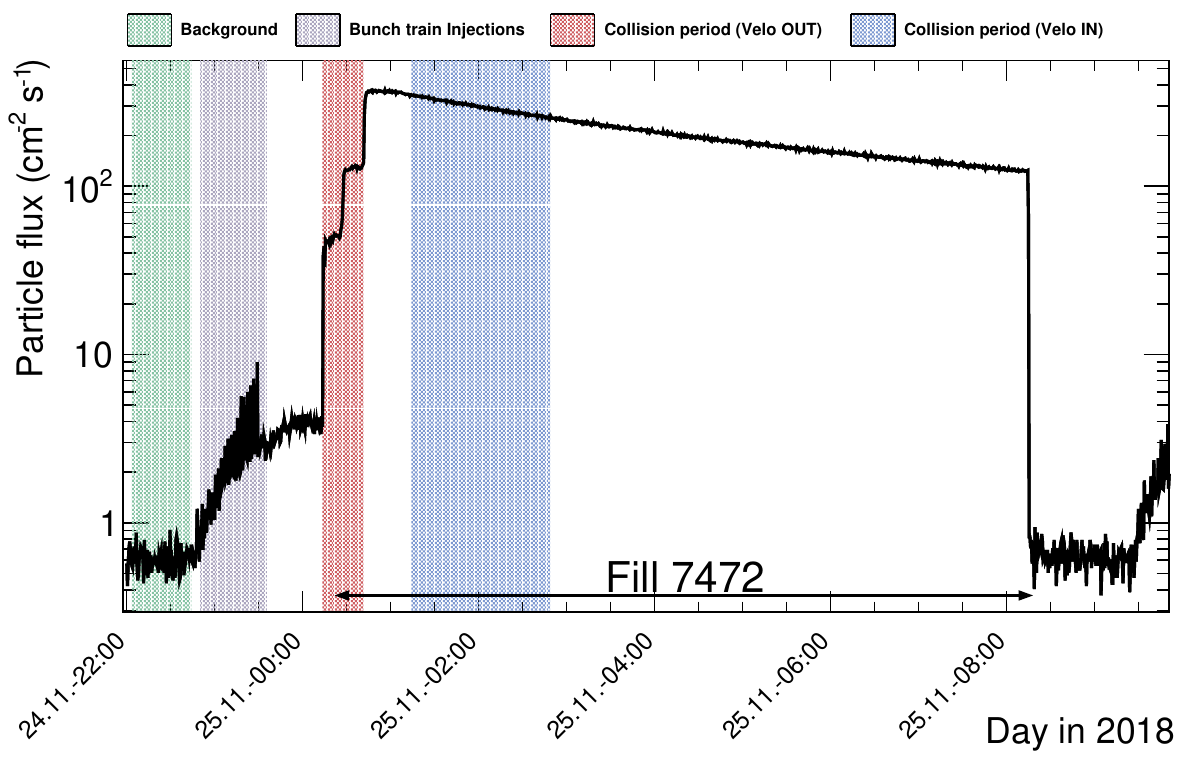}
	\caption{Fill 7472 - 25 November 2018. Timeline of the measured particle hit rate measured with detector E5. Color-shaded areas indicate the time ranges: background, bunch injections, collision period with VELO retracted (VELO OUT) and collision period with VELO inserted (VELO IN).}
	\label{fig:timeline_fill_7472}
\end{figure}

Figure~\ref{fig:timeline_fill_7472} shows the radiation level as a function of time as measured by detector E5 on 25 November 2018 around fill~7472. Four time intervals are highlighted by shaded regions:
\begin{itemize}
	\item \textit{Background radiation}, originating from the natural radiation environment and from decays of radioisotopes produced by detector and material activation during previous collision periods~\cite{Bergmann_2025};
	\item An increase in the radiation level with superimposed sharp peaks corresponding to \textit{bunch train injections};
	\item The onset of the \textit{collision period}, observed as step-like increase in the radiation level;
	\item A further increase approximately 60\,s after the start of the fill, which is attributed to the \textit{insertion of the Vertex Locator (VELO)}, introducing additional material along the beam line from which scattered radiation reaches the detector.
\end{itemize}

\begin{figure}[tbp]
	\centering
	\includegraphics[width=0.99\linewidth]{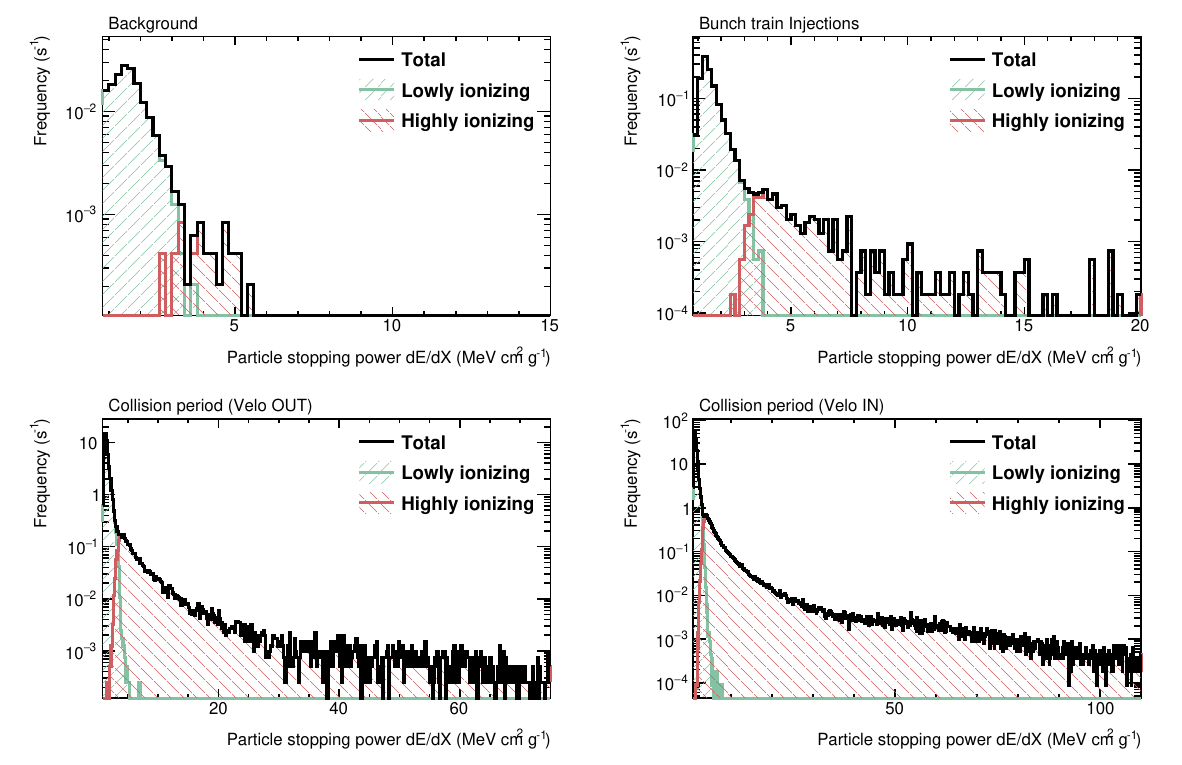}
	\caption{Fill 7472 - 25 November 2018 (detector E5). Stopping power distribution as observed in above defined regions separated for lowly (green shaded) and highly (red shaded) ionizing particle signatures for the time ranges defined in Fig.~\ref{fig:timeline_fill_7472}: background, bunch injections, collision period with VELO retracted (VELO OUT) and collision period with VELO inserted (VELO IN).}
\label{fig:dedx_fill_7472}
\end{figure}

\begin{figure}[tbp]
\centering
\includegraphics[width=0.99\linewidth]{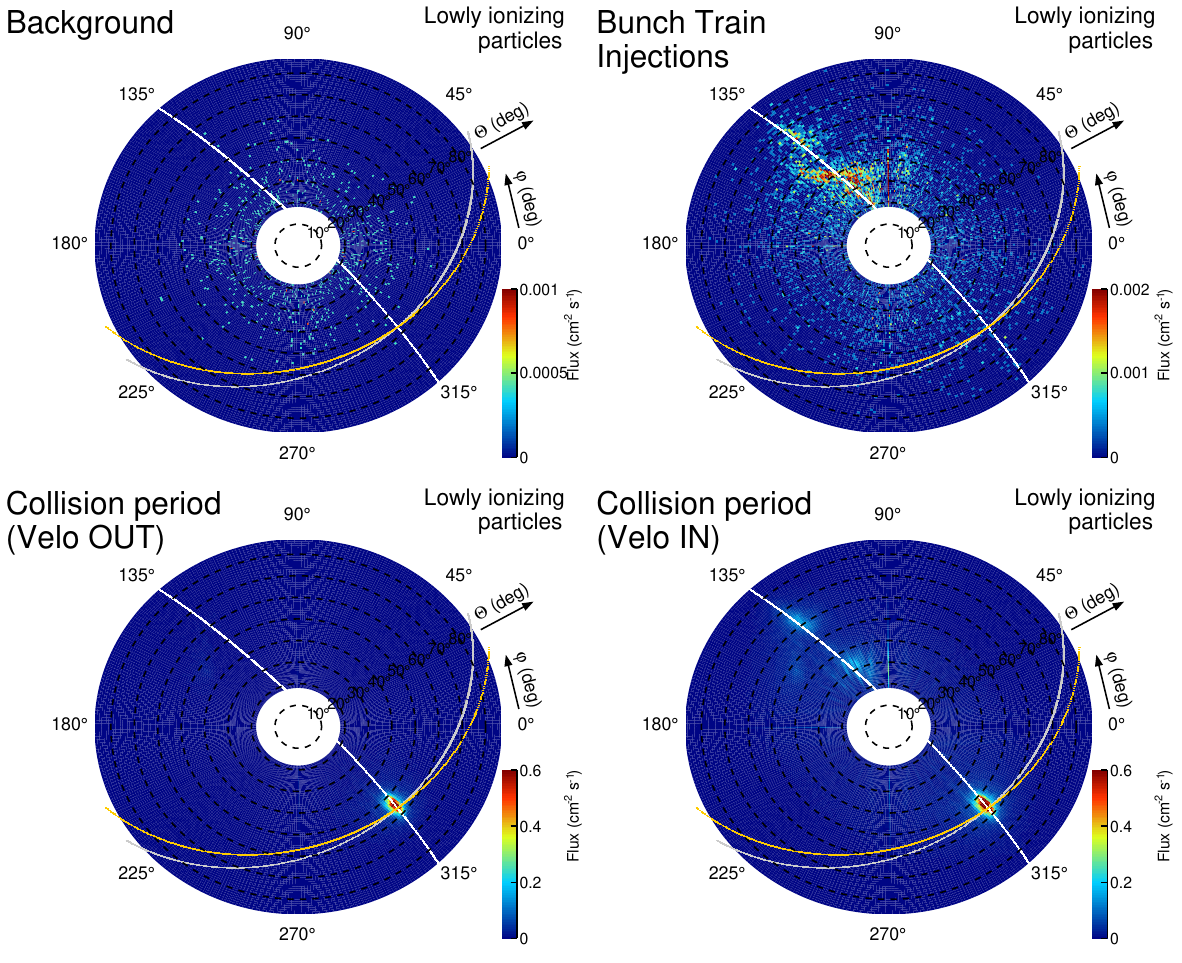}
\caption{Fill 7472 - 25 November 2018 (detector E5). Directionality map of lowly ionizing particle signatures for the time ranges defined in Fig.~\ref{fig:timeline_fill_7472}:  background, bunch injections, collision period with VELO retracted (VELO OUT) and collision period with VELO inserted (VELO IN). The $x$, $y$, and $z$-axis (beamline) of the physics coordinate systems are indicated by white, gray, and orange lines, respectively.}
\label{fig:angles_lip_fill_7472}
\end{figure}

\begin{figure}[tbp]
\centering
\includegraphics[width=0.99\linewidth]{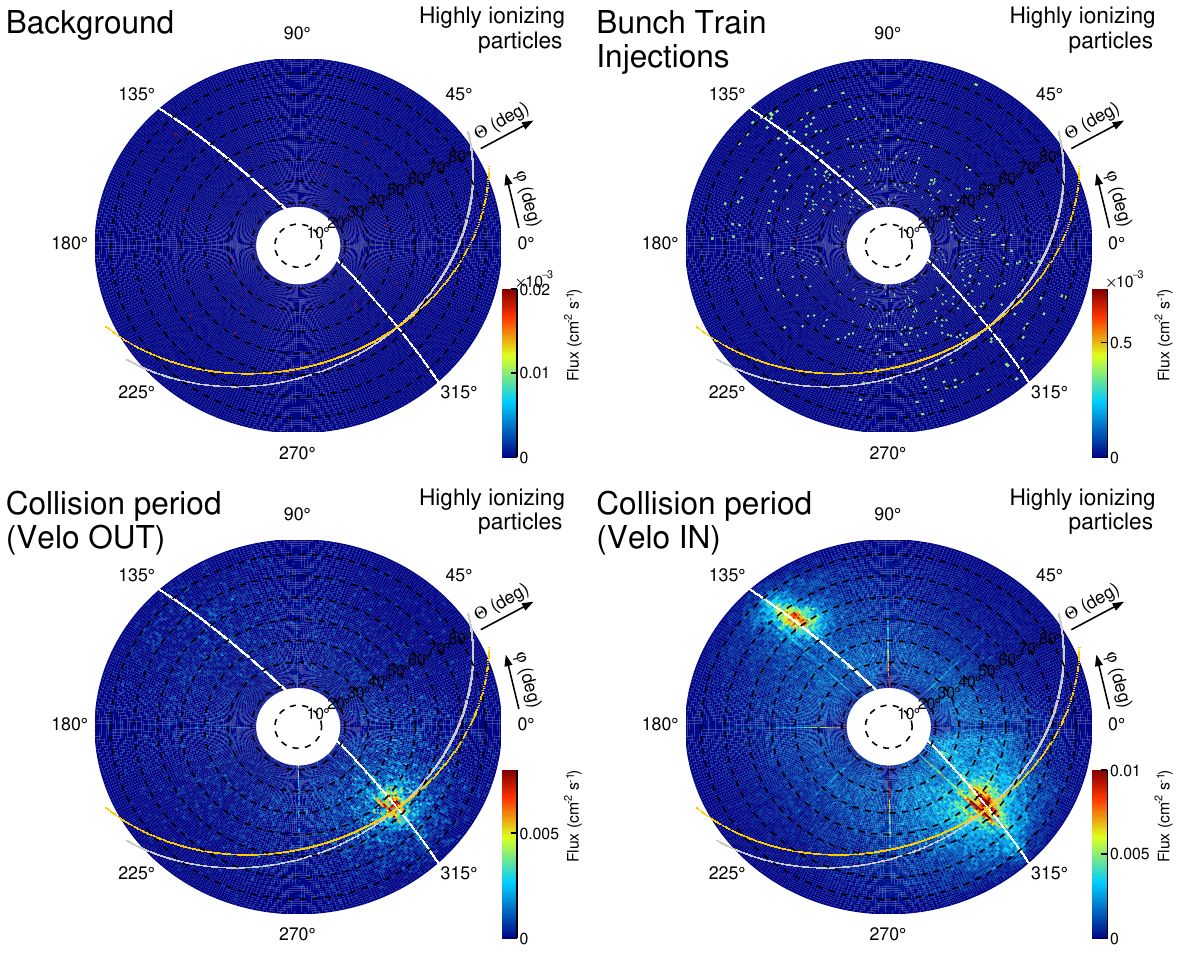}
\caption{Fill 7472 - 25 November 2018 (detector E5). Directionality map of highly ionizing particle signatures for the time ranges defined in Fig.~\ref{fig:timeline_fill_7472}:  background, bunch injections, collision period with VELO retracted (VELO OUT) and collision period with VELO inserted (VELO IN). The $x$, $y$, and $z$-axis (beamline) of the physics coordinate systems are indicated by white, gray, and orange lines, respectively.}
\label{fig:angles_hip_fill_7472}
\end{figure}

\noindent The $dE/dx$ spectra for these time intervals are given in Fig.~\ref{fig:dedx_fill_7472}, while the corresponding directionality maps are shown separately for LIPs and HIPs in Figs.~\ref{fig:angles_lip_fill_7472} and~\ref{fig:angles_hip_fill_7472}, respectively. The following observations are made:
\begin{itemize}
	\item The background radiation particle field consists predominantly of LIPs with an omnidirectional angular distribution;
	\item During bunch injection periods, the LIP component exhibits a directional preference aligned with the $x$-axis of the physics frame $x_{\textrm{phys}}$, visible as an increase of the rate from a slice around $\varphi \approx 315^{\circ}$. In addition, HIPs begin to appear and are distributed omnidirectionally;
	\item During the ramp up and early collision phase, both LIPs and HIPs originate predominantly from a single source: the interaction point IP8. This is reflected by an elliptical feature in the directionality maps centered at $\theta \approx 57^{\circ}$ and $\varphi \approx 135^{\circ}$. The broader angular distribution observed for HIPs is consistent with their lower velocities and correspondingly higher scattering probabilities. In this time interval, the fraction of HIPs relative to the total particle rate increases noticeably;
	\item With the insertion of the VELO, an additional radiation source appears along $x_{\textrm{phys}}$ which is attributed to scattering in the now inserted VELO detector. While the contribution from IP8 remains constant, this new source leads to an almost twofold increase in the overall detected particle flux. For LIPs, the angular distribution continues to be dominated by particles originating from IP8. In contrast, HIPs now show comparable contributions from both IP8 and the VELO region. In the $dE/dx$ spectra, a significant enhancement of highly ionizing particles above $50$\,MeV\,cm$^2$\,g$^{-1}$ is observed.
\end{itemize} 

\noindent Corresponding results obtained with detector G4 are shown in Figs.~\ref{fig:timeline_fill_7472_g4},~\ref{fig:dedx_fill_7472_g4},~\ref{fig:angles_lip_fill_7472_g4}, and~\ref{fig:angles_lip_fill_7472_g4} of Appendix A confirming the trends observed with detector E5.
%\noindent $dE/dx$ spectra indicate clear increase of highly ionizing events after insertion of the VELO. These are mostly slow particles at short range. In the MoEDAL NTDs they are responsible for shallow pits.
%
%

\subsection{Backprojection to the physics coordinate system and study of IP8}

The measured angle maps are translated into the particle-trajectory representation in the physics system, $\vec{r}_{\mathrm{phys}}$, through the relation
\begin{equation}
	\vec{r}_{\mathrm{phys}} =  \vec{p} +  \lambda (\mathbf{A} \vec{d}),
	\label{eq:3d_line}
\end{equation}
\noindent where the transformation matrix $\mathbf{A}$ is determined from the detector's unit axes and $\vec{p}$ denotes the detector position in the physics frame; both are listed in Tab.~\ref{tab:positions}. The directional vector $\vec{d}$ is given by
\begin{equation}
	\vec{d} = \begin{pmatrix}
		\cos \varphi \sin \theta \\
		\sin \varphi\sin \theta \\
		\cos \theta
	\end{pmatrix},
\end{equation}
\noindent with the measured $\varphi$ and $\theta$ values. The intersection of the trajectories with the $xy$-plane is determined by evaluating the 3D-line parameterization (Eq.~\ref{eq:3d_line}) at $\lambda_{\mathrm{xy}}$, obtained by requiring that the $z$-coordinate of the trajectory is zero, $\left( \vec{r}_{\mathrm{phys}} \right)_{z} \stackrel{!}{=} 0$, and analogously for the projection onto the $xz$-plane, where $\lambda_{\mathrm{xz}}$ is found from $\left( \vec{r}_{\mathrm{phys}} \right)_{y} \stackrel{!}{=} 0$.
In this way, for each bin $i$ of the directionality maps the corresponding $(\varphi_{i},\theta_{i})$ are backprojected onto the $xy$- and $xz$-planes while preserving the bin content. Because of the detector's location relative to the axes of the physics coordinate system, the resolving power in the $yz$-plane is limited. It is therefore not shown.

\begin{figure}[tbp]
	\centering
	\includegraphics[width=0.99\linewidth]{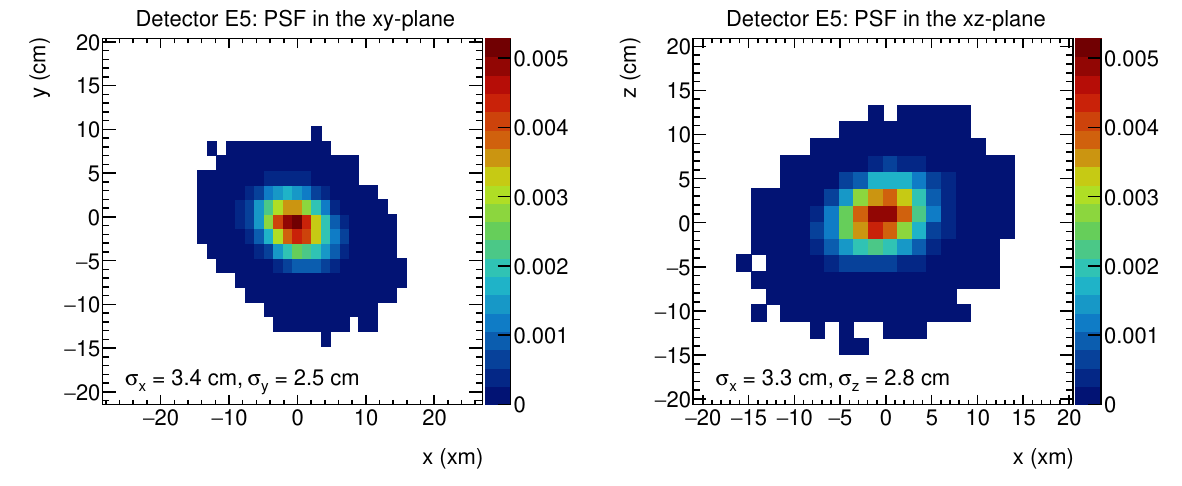}
	\caption{Point spread functions in the $xy$- and $xz$-plane of detector E5 obtained by backprojection of the experimentally determined angular resolution.} 
	\label{fig:unfolding_psf_e5}
\end{figure}

The projections obtained in this way are a convolution of the spatial extent of IP8, multiple scattering of particles along their path to the detector, and the angular reconstruction resolution. The last of these contributions is corrected for in the $xy$- and $xz$-planes by a two-dimensional unfolding with point spread functions (PSFs). The PSFs are obtained by applying the backprojection to angular distribution maps centered at $(\varphi_{\mathrm{mean}}, \theta_{\mathrm{mean}})$ smeared with a double Gaussian along $\varphi$ and a single Gaussian along $\theta$. The widths of these distributions are taken from the test measurements in Sec.~\ref{sec:angle_reco} as $\langle \sigma_{\varphi,1} \rangle=1.02^{\circ}$, $\langle \sigma_{\varphi,2} \rangle=3.02^{\circ}$, $\theta_{\mathrm{E5}} = 2.76^{\circ}$, and $\theta_{\mathrm{G4}} = 3.16^{\circ}$, where the $\theta$ widths are determined by evaluating Eq.~\ref{eq:res_theta} at $\theta = 57^{\circ}$ and $\theta = 44.5^{\circ}$ for detectors E5 and G4, respectively. The resulting PSFs are shown in Fig.~\ref{fig:unfolding_psf_e5} and~\ref{fig:unfolding_psf_g4}.

\begin{figure}[tbp]
	\centering
	\includegraphics[width=0.99\linewidth]{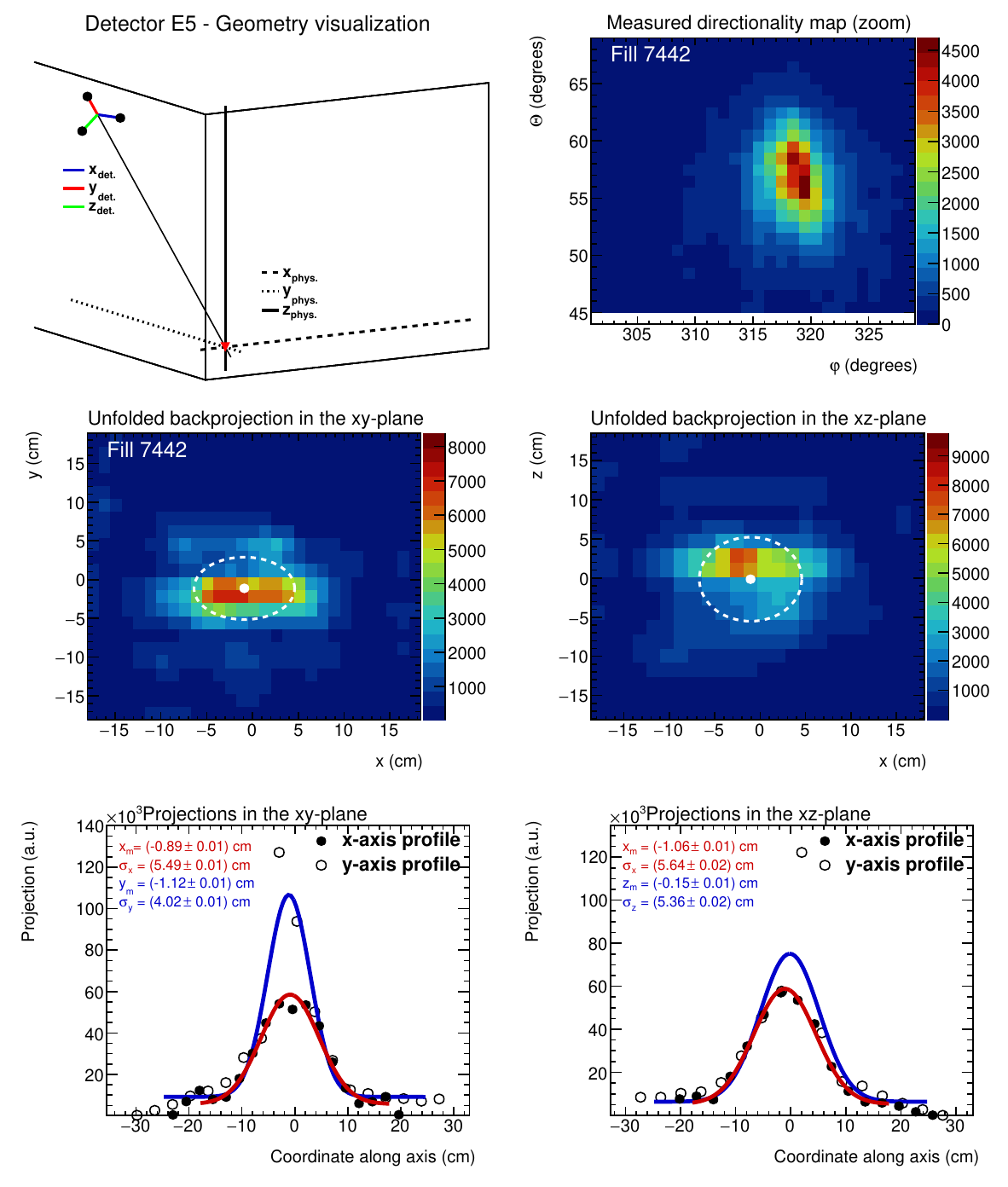}
	\caption{Fill 7442 on 13 November 2018, detector E5. (\textit{top left}) Detector coordinates and Cartesian unit axes represented in the physics frame. The line indicates the trajectory defined by the centroid ($\varphi_{\textrm{centr.}},\theta_{\textrm{centr.}}$) from the measured directionality map (\textit{top right}); Unfolded backprojections to the $xy$- (\textit{middle left}) and $xz$-plane (\textit{middle right}); Projection of above histograms onto $x_{\mathrm{phys}}$, $y_{\mathrm{phys}}$ (\textit{bottom left}) and $x_{\mathrm{phys}}$, $z_{\mathrm{phys}}$ (\textit{bottom right}). These are fitted with Gaussian distributions to obtain the centroid positions and width. The fit results are graphically indicated in the \textit{middle-row} panels.}
	\label{fig:ip_width_7444_e5}
\end{figure}

Figures~\ref{fig:ip_width_7444_e5} and~\ref{fig:ip_width_7444_g4} show the unfolded backprojections onto the physics $xy$- and $xz$-planes for fill 7442 on 13 November 2018, for detectors E5 and G4, respectively. These distributions are projected onto each axis and fitted with Gaussians to obtain the absolute shift $\Delta_{i}$ and the width $\sigma_{i}$ along axis $i$, with $i \in \{x,y,z\}$. The LIP directionality maps are used as input, as they provide better precision due to their lower scattering probability compared with HIPs.

\begin{figure}[tbp]
	\centering
	\subfigure[]{
		\includegraphics[width=0.99\linewidth]{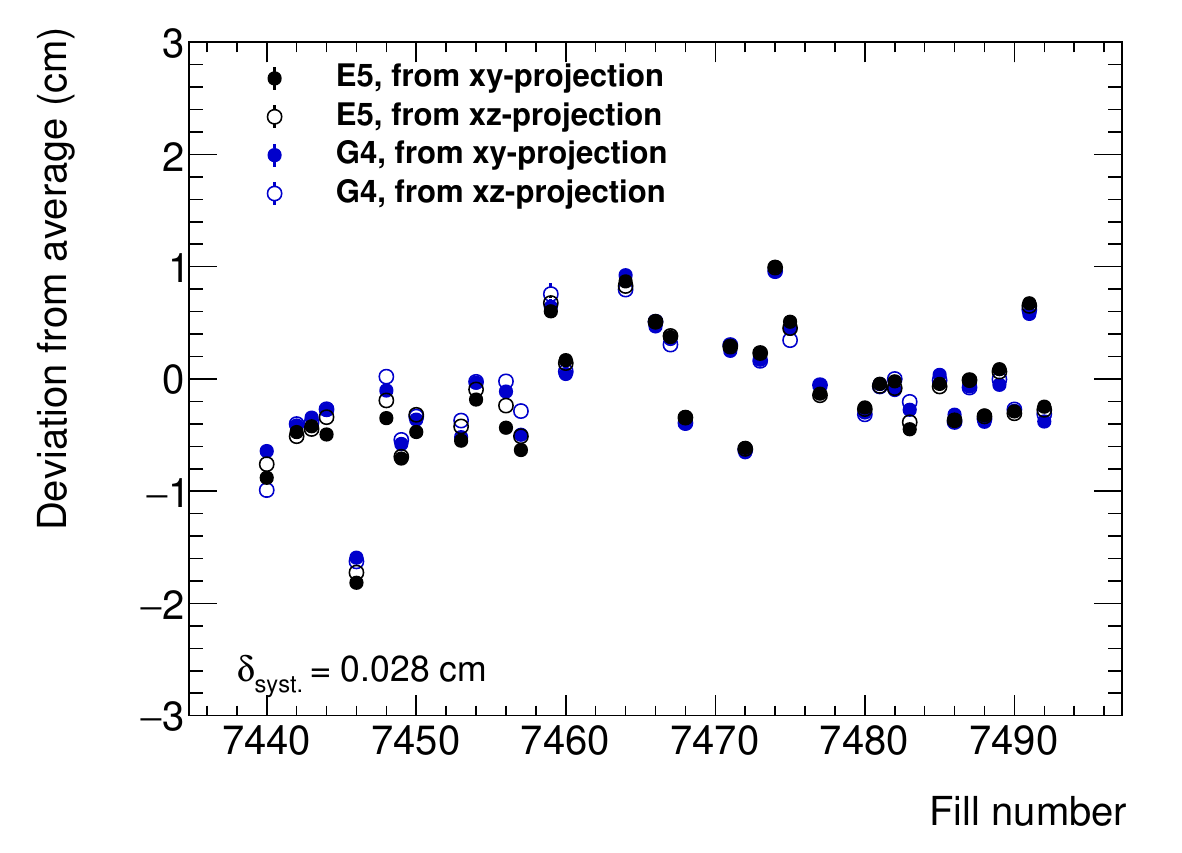}}
	\subfigure[]{
		\includegraphics[width=0.99\linewidth]{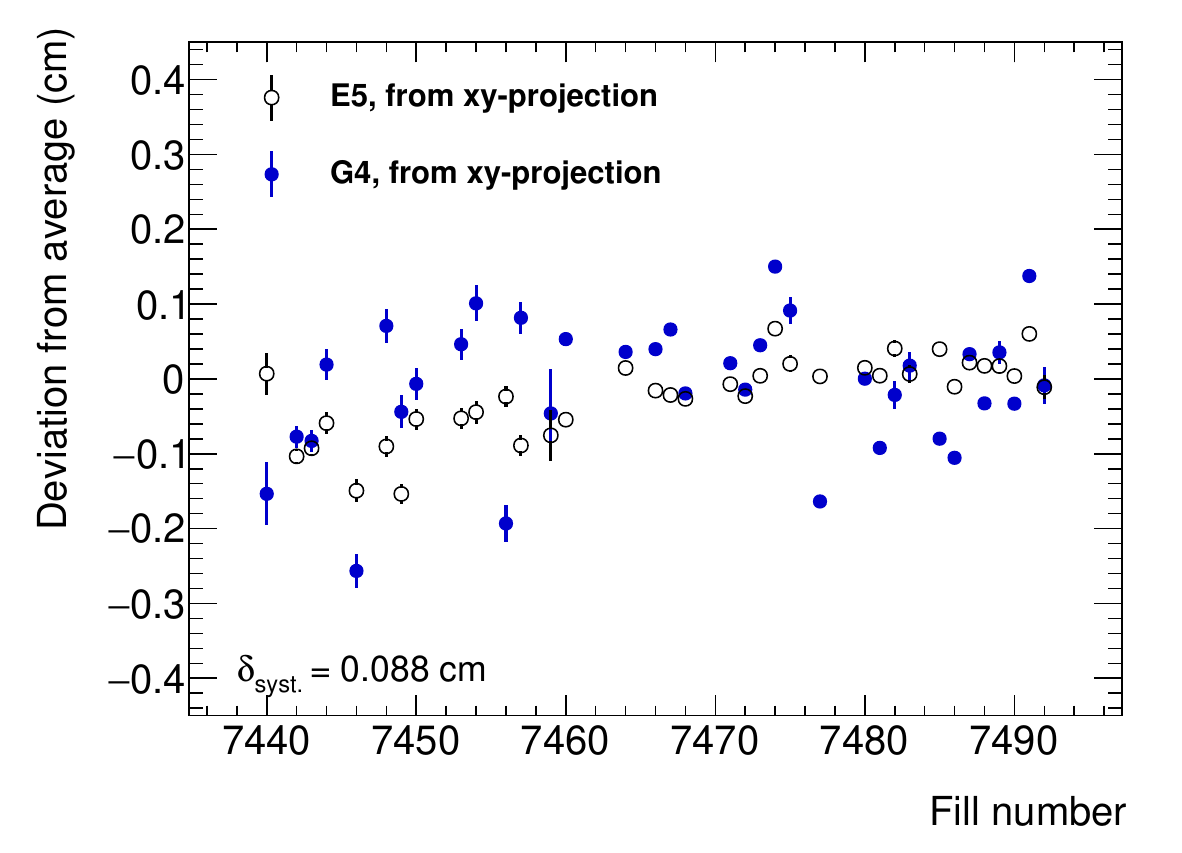}}
	\subfigure[]{
		\includegraphics[width=0.99\linewidth]{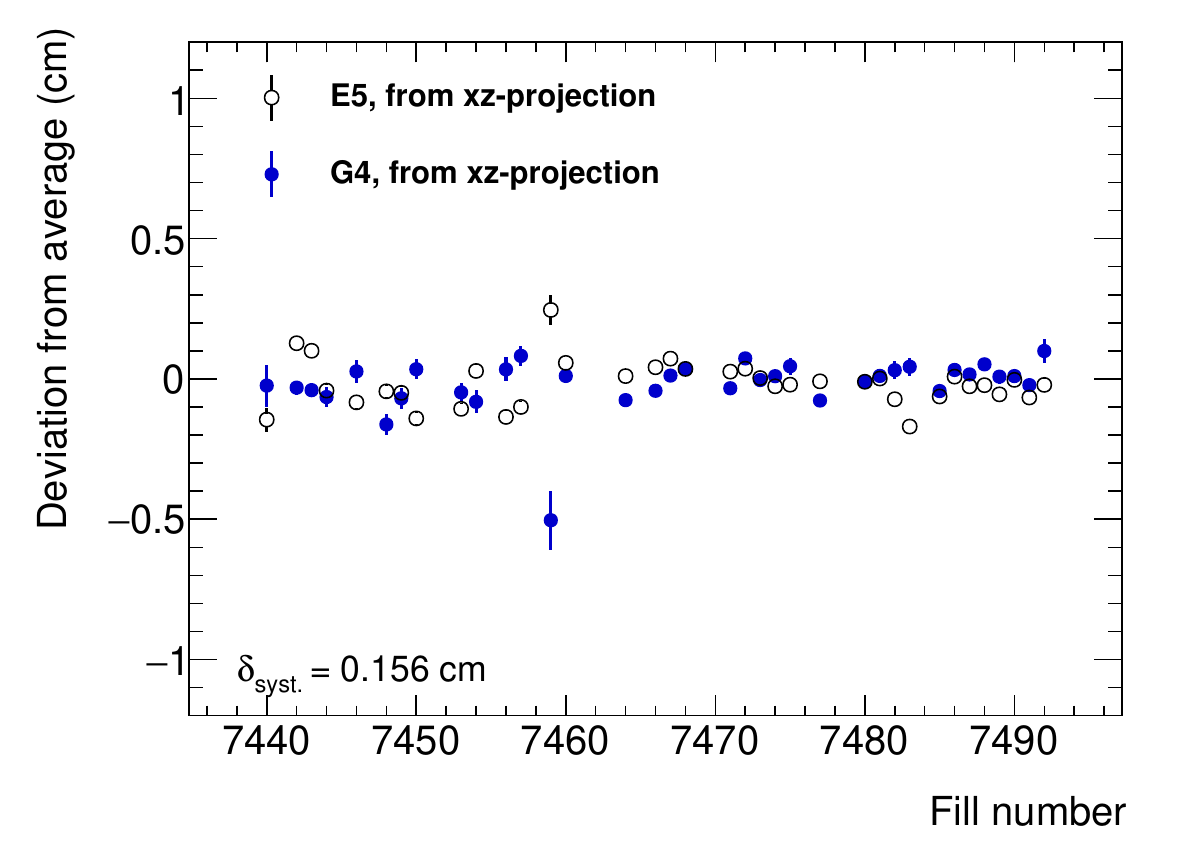}}
	\caption{Fill-by-fill variation of the IP8 projections' centroid along the unit axes of the physics coordinate system as a function of the fill number as obtained from different projections and detectors: (a) along $x_{\mathrm{phys}}$ extracted from the $xy$ and $xz$-plane projections; (b) along $y_{\mathrm{phys}}$ from the $xy$-projection; (c) along  $z_{\mathrm{phys}}$.}
	\label{fig:shifts_vs_fill_number}
\end{figure}

Figure~\ref{fig:shifts_vs_fill_number} shows the deviation of the IP ellipse centroid from its fill-averaged position along the coordinate axes of the physics coordinate system,
\begin{equation}
	\Delta x_i = x_i - \frac{\sum_i x_i}{n_{\mathrm{fills}}},
\end{equation}
\noindent as a function of fill number~\(i\) (a). The corresponding quantities for the \(y\) and \(z\) coordinates are shown in~(b) and~(c), respectively. Referencing each measurement to the fill-averaged centroid largely compensates for detector misalignment, such that the remaining variations are expected to be dominated by methodological effects. Excellent agreement is observed between the different detectors and, where available, between results obtained from different projection planes.

Systematic uncertainties are estimated from the spread among independent measurements. For the \(x\) coordinate, the systematic uncertainty is defined as the average, over all fills, of the standard deviation of the four available measurements. For the \(y\) and \(z\) coordinates, it is derived from the standard deviation of the detector-to-detector differences across all fills. The resulting systematic uncertainties of the absolute-shift measurements are $\delta_{x}^{\mathrm{shift}} = 280\,\mu\mathrm{m}$, $\delta_{y}^{\mathrm{shift}} = 880\,\mu\mathrm{m}$, and $\delta_{z}^{\mathrm{shift}} = 1.5\,\mathrm{mm}$.

\begin{figure}[tbp]
	\centering
	\subfigure[]{
		\includegraphics[width=0.99\linewidth]{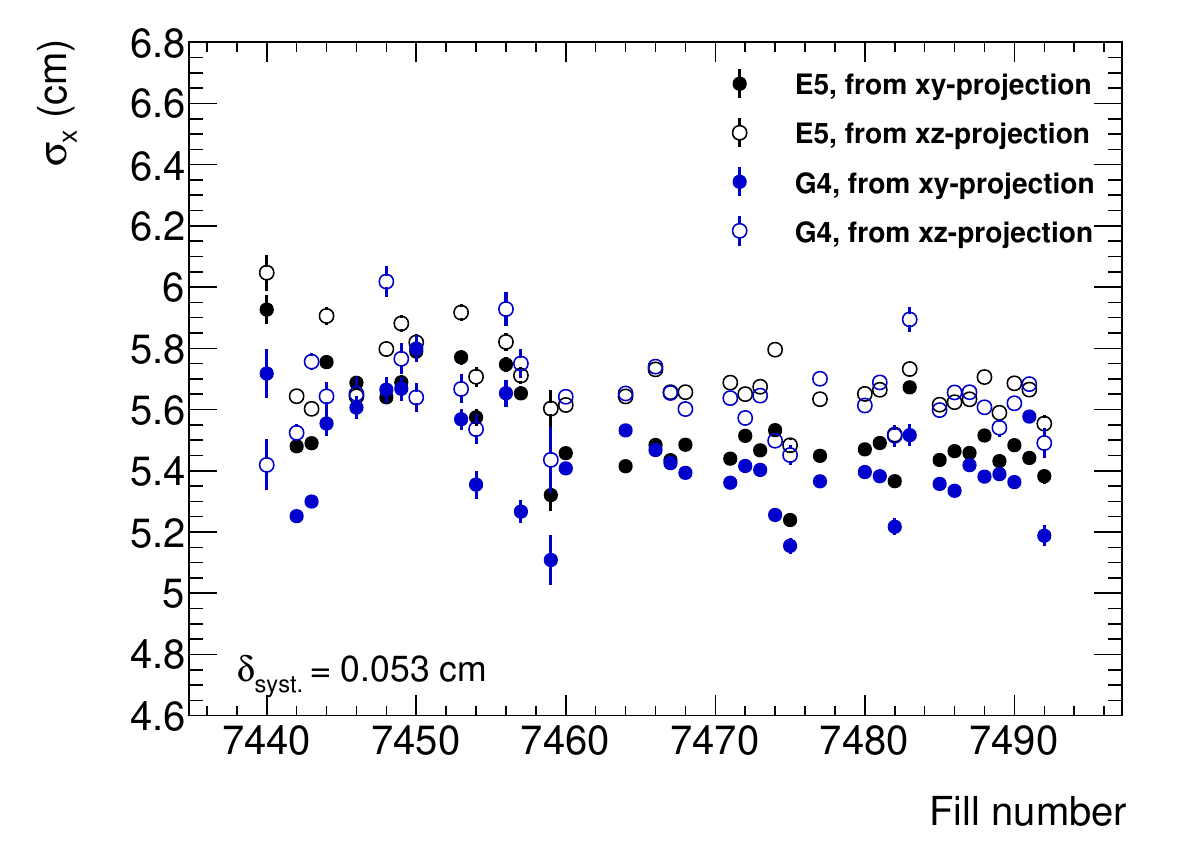}}
	\subfigure[]{
		\includegraphics[width=0.99\linewidth]{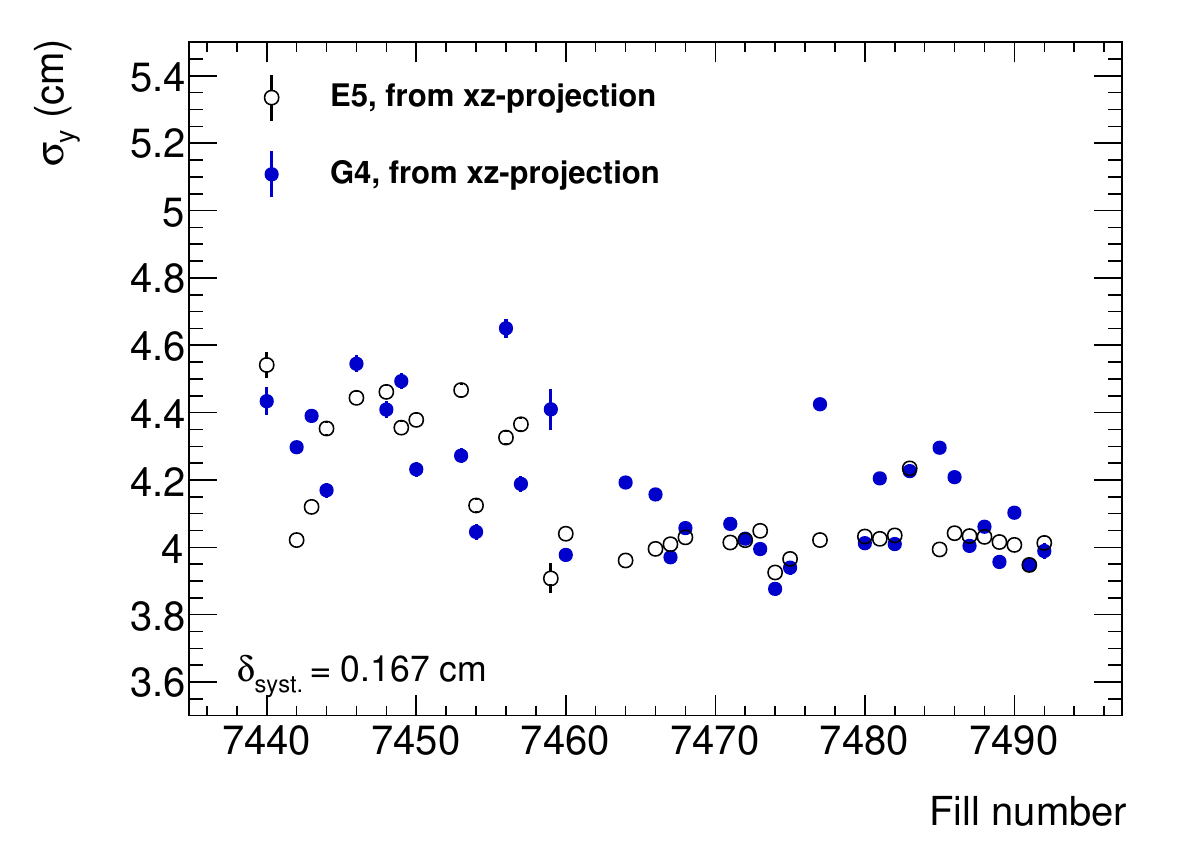}}
	\subfigure[]{
		\includegraphics[width=0.99\linewidth]{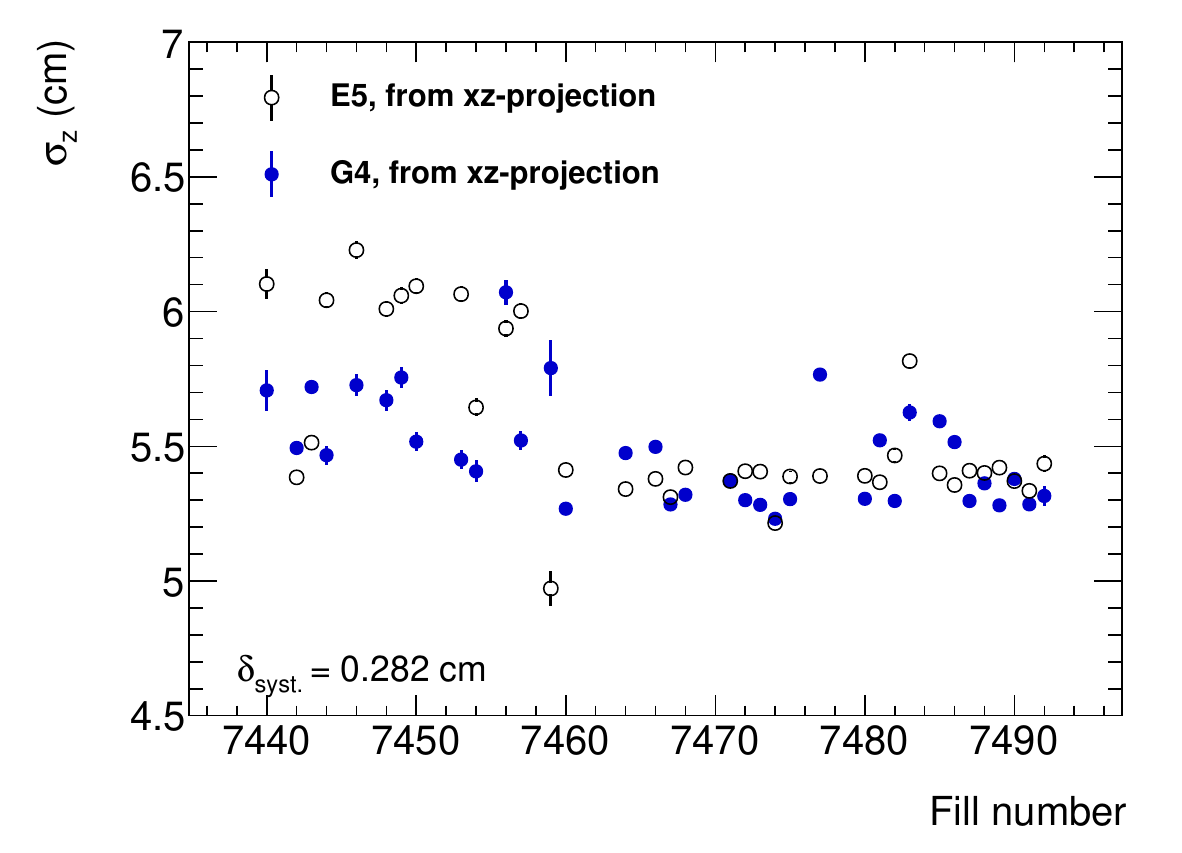}}
	\caption{Width of the measured IP8 projections along the unit axes of the physics coordinate system as a function of the fill number as obtained from different projections and detectors: (a) along $x_{\mathrm{phys}}$ extracted from the $xy$ and $xz$-plane projections; (b) along $y_{\mathrm{phys}}$ from the $xy$-projection; (c) along  $z_{\mathrm{phys}}$.}
	\label{fig:sigma_vs_fill_number}
\end{figure}

Figure~\ref{fig:sigma_vs_fill_number} shows the widths of the reconstructed interaction region along the coordinate axes of the physics coordinate system as a function of fill number. The systematic uncertainties are evaluated using the same procedure as for the centroid-shift measurements, yielding $\delta_{x}^{\mathrm{width}} = 530\,\mu\mathrm{m}$, $\delta_{y}^{\mathrm{width}} = 1.7\,\mathrm{mm}$, and $\delta_{z}^{\mathrm{width}} = 2.8\,\mathrm{mm}$.

The measured widths correspond to the convolution of the intrinsic spatial extent of the IP8 luminous region with the broadening induced by multiple Coulomb scattering of the particles along their trajectories to the detectors. The reconstructed widths range from approximately $4$ to $6\,\mathrm{cm}$ and exhibit a dependence on fill number. In particular, widths measured for fills recorded before 21~November~2018 (up to fill~7460) are larger by about $5\%$. This discontinuity coincides with the reduction of the bunch spacing from \(100\,\mathrm{ns}\) to \(75\,\mathrm{ns}\), as reported in Ref.~\cite{Jowett:2693921}.

\subsection{Signatures of high dE/dx particles}
\label{sec:highdedx}
\begin{figure}[tbp]
	\centering
	\subfigure[]{
		\includegraphics[width=0.99\linewidth]{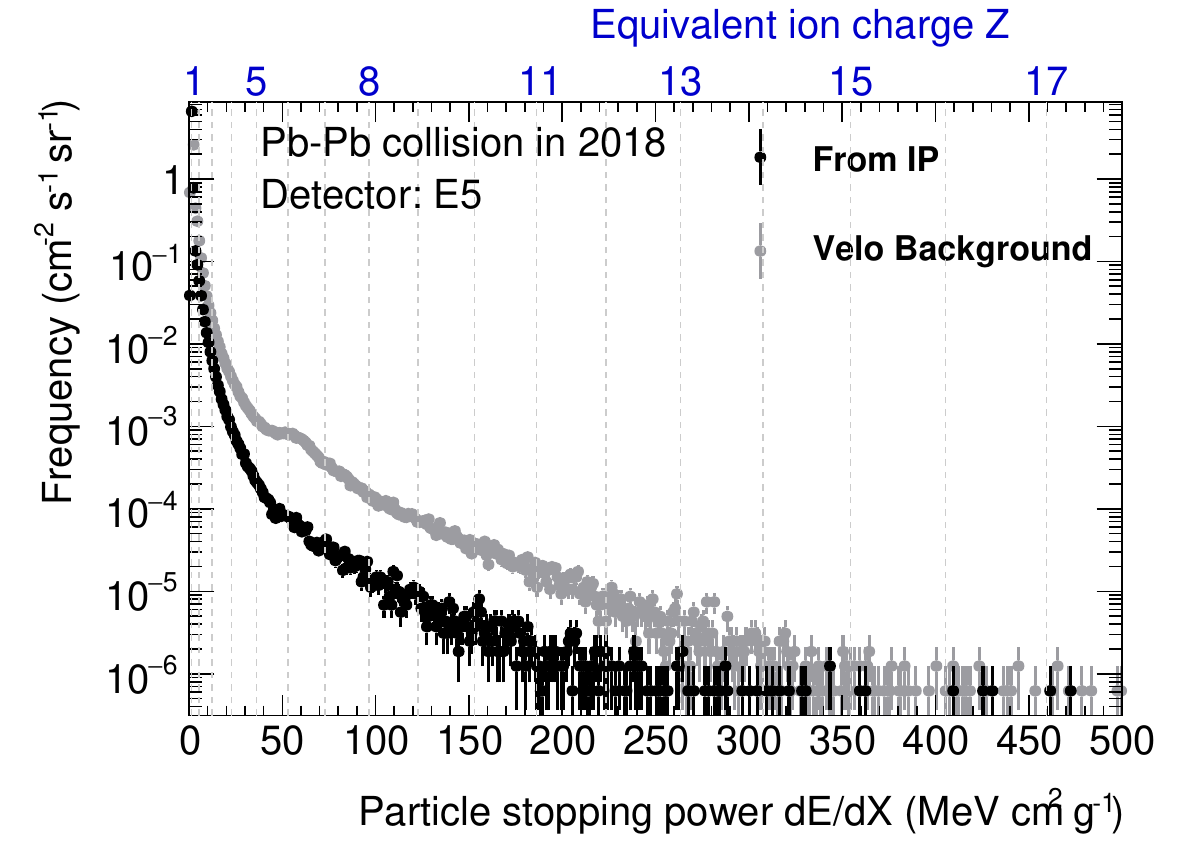}}
	\subfigure[]{
		\includegraphics[width=0.99\linewidth]{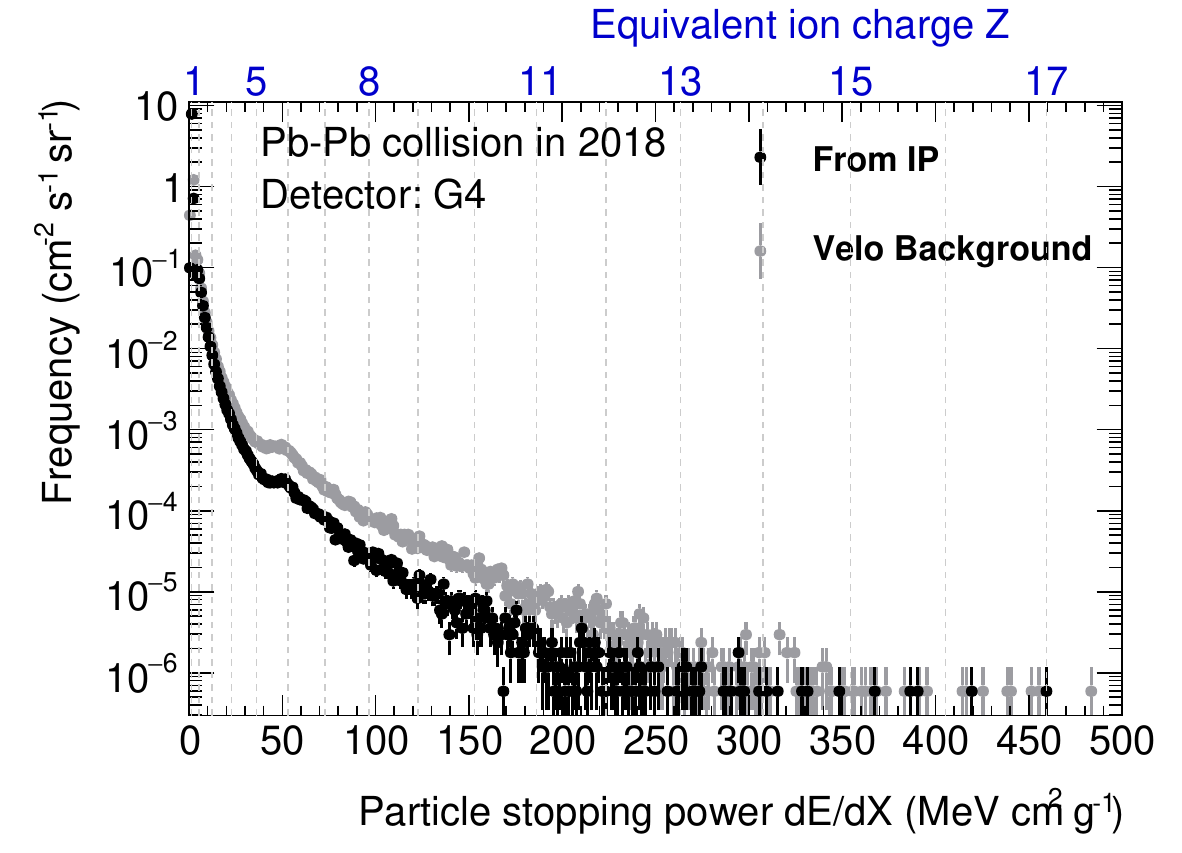}}
	\caption{
		$dE/dx$ spectra of particles originating from the interaction point (IP) and from the background region, measured with detectors E5 (a) and G4 (b). The data are integrated over the full 2018 Pb--Pb collision data-taking period. For detector E5, IP candidates were selected within $\varphi_{\mathrm{IP}}^{\mathrm{E5}} \in [310^{\circ},328^{\circ}]$ and $\theta_{\mathrm{IP}}^{\mathrm{E5}} \in [44^{\circ},68^{\circ}]$, while background candidates were selected within $\varphi_{\mathrm{Bgr}}^{\mathrm{E5}} \in [95^{\circ},177^{\circ}]$ and $\theta_{\mathrm{Bgr}}^{\mathrm{E5}} \in [20^{\circ},86^{\circ}]$. For detector G4, the corresponding selections were $\varphi_{\mathrm{IP}}^{\mathrm{G4}} \in [135^{\circ},160^{\circ}]$ and $\theta_{\mathrm{IP}}^{\mathrm{G4}} \in [34^{\circ},54^{\circ}]$ for IP candidates, and $\varphi_{\mathrm{Bgr}}^{\mathrm{G4}} \in [270^{\circ},328^{\circ}]$ and $\theta_{\mathrm{Bgr}}^{\mathrm{G4}} \in [20^{\circ},86^{\circ}]$ for background candidates.}
	\label{fig:dedx_moedal_ip_bgr}
\end{figure}

Figure~\ref{fig:dedx_moedal_ip_bgr} compares the $dE/dx$ spectra of particles originating from IP8 with those from the background region, as measured by detector E5 (a) and G4 (b). The spectra are integrated over the full Timepix3 data-taking period during Pb--Pb collisions in 2018. Dashed vertical lines indicate the expected $dE/dx$ values for penetrating particles with effective ion charge $Z$. As expected, all spectra are dominated by singly charged penetrating particles. However, the spectra reconstructed in the background regions exhibit significantly more pronounced tails towards higher $dE/dx$.

Considering the particle identification capabilities and the $dE/dx$ linearity across the evaluated angular range discussed in Sec.~\ref{sec:dEdX_reco}, candidates with $dE/dx \geq 80$\,MeV\,cm$^{2}$\,g$^{-1}$ are selected and further analyzed. This threshold corresponds to a relativistic ($\beta \approx 1$) particle with $Z \gtrsim 7$. The search is restricted to particles originating from IP8. After applying these selection criteria, 1586 events remain in detector E5 and 2587 in detector G4.

\begin{figure}[tbp]
	\centering
	\subfigure[]{\includegraphics[width=0.99\linewidth,page=3]{dedx_E5_high_dedx_sel.pdf}}
	\subfigure[]{\includegraphics[width=0.99\linewidth,page=1]{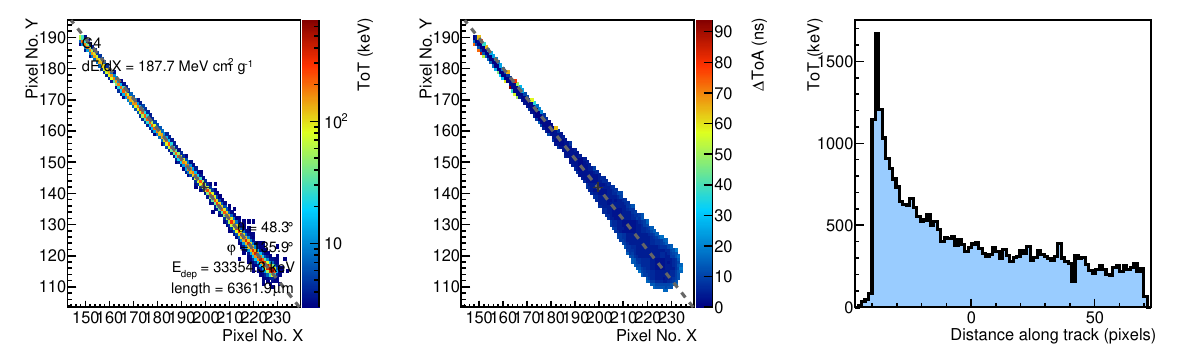}}
%	\subfigure[]{\includegraphics[width=0.99\linewidth,page=339]{dedx_G4_high_dedx.pdf}}
	\caption{Examples of events with $dE/dx$ $\geq 80$\,MeV\,cm$^{2}$\,g$^{-1}$ showing Bragg behavior. Observed around IP8 with detector E5 (a) and G4 (b). ToT in keV (left), ToA difference within the track (middle) and the energy projection to the line defined by the track orientation through the volumetric centroid of the event (right).}
	\label{fig:events_bragg}
\end{figure}

\begin{figure}[tbp]
	\centering
	\subfigure[]{\includegraphics[width=0.99\linewidth,page=4]{dedx_E5_high_dedx_sel.pdf}}
	\subfigure[]{\includegraphics[width=0.99\linewidth,page=2]{dedx_G4_high_dedx_sel.pdf}}
	%\subfigure[]{\includegraphics[width=0.99\linewidth,page=84]{dedx_E5_high_dedx.pdf}}
	\subfigure[]{\includegraphics[width=0.99\linewidth,page=1]{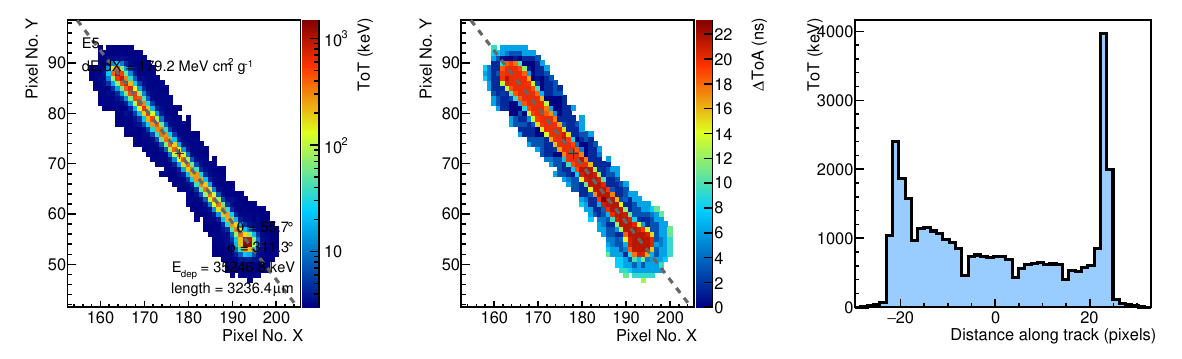}}
	\caption{Examples of events with $dE/dx$ $\geq 80$\,MeV\,cm$^{2}$\,g$^{-1}$ showing fragmentation behavior; Multi-prong events observed around IP8 with detector E5 (a) and G4 (b); Possible nuclear interaction with heavy recoil and lighter outgoing particle (c). ToT in keV (left), ToA difference within the track (middle) and the energy projection to the line defined by the track orientation through the volumetric centroid of the event (right).}
	\label{fig:events_fragmentation}
\end{figure}

\begin{figure}[tbp]
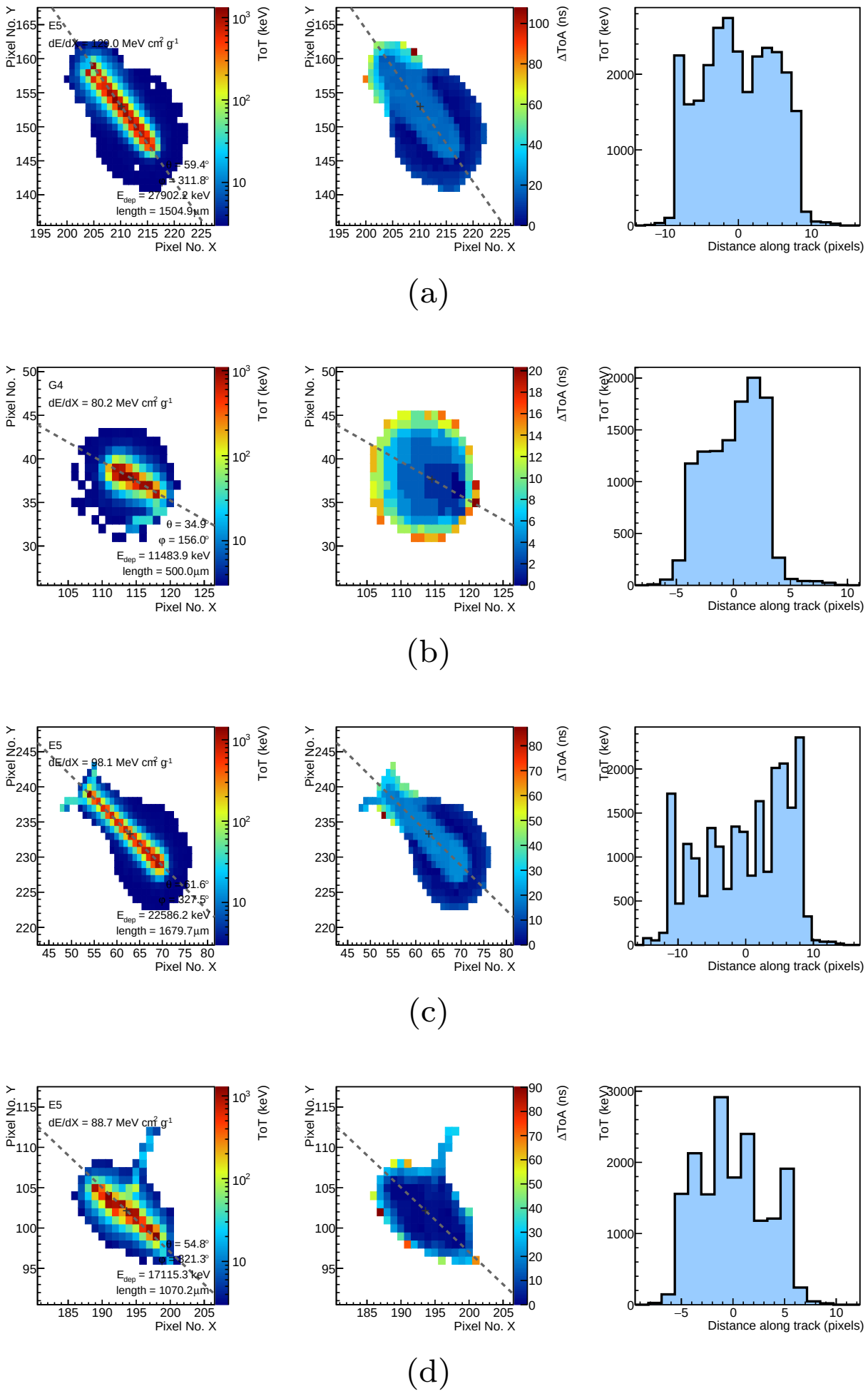

	\centering
	\subfigure[]{\includegraphics[width=0.99\linewidth,page=5]{dedx_E5_high_dedx_sel.pdf}}
	\subfigure[]{\includegraphics[width=0.99\linewidth,page=3]{dedx_G4_high_dedx_sel.pdf}}
	\subfigure[]{\includegraphics[width=0.99\linewidth,page=2]{dedx_E5_high_dedx_sel.pdf}}
	\subfigure[]{\includegraphics[width=0.99\linewidth,page=6]{dedx_E5_high_dedx_sel.pdf}}
	\caption{Examples of events with $dE/dx$ $\geq 80$\,MeV\,cm$^{2}$\,g$^{-1}$ showing penetrating-particle behavior; Observed around IP8 with detector E5 (a),(c),(d) and G4 (b). The tracks in (b) and (c) are accompanied by discernible $\delta$-rays clearly indicating a penetrating particle. ToT in keV (left), ToA difference within the track (middle) and the energy projection to the line defined by the track orientation through the volumetric centroid of the event (right).}
	\label{fig:events_penetrating}
\end{figure}

The high-$dE/dx$ signatures identified in this manner can be further classified into the following categories: 
\begin{enumerate} 
	\item \textit{Bragg-curve events}. These correspond to particles that stop within the detector volume and exhibit a characteristic Bragg peak near the end of their trajectory. Representative examples are shown in Fig.~\ref{fig:events_bragg}. Such events are characterized by a pronounced increase in energy deposition toward one end of the track. Since the particles come to rest within the sensor, their total kinetic energy can be determined directly from the measured deposited energy. The particles presented in Fig.~\ref{fig:events_bragg} have total energies of 29\,MeV and 33\,MeV, respectively. Owing to the strong energy-deposition gradient along the track, the skeletonization procedure used prior to the $\theta$-angle reconstruction may fail, resulting in an inaccurate determination of the elevation angle. 
	
	\item \textit{Fragmentation-like events}. These events typically appear either as multi-prong topologies, as illustrated in Fig.~\ref{fig:events_fragmentation}(a) and (b), or as track-like events accompanied by localized regions of high energy deposition at both ends of the trajectory, as shown in Fig.~\ref{fig:events_fragmentation}(c). For multi-prong structures, the concept of a single $dE/dx$ value is generally not well defined. In such cases, the tracking algorithm estimates the particle direction primarily from the subset of pixels with the highest deposited energy. 
	
	\item \textit{Penetrating particles}. In these events, the energy deposition remains approximately uniform along the visible particle trajectory. Representative examples are shown in Fig.~\ref{fig:events_penetrating}. Events in this category are most likely fragments either with the Bragg peak occurring beyond the sensitive volume or the Bragg peak being obscured by projection effects. In the MoEDAL radiation environment, these could also be the results of fast neutron interactions in silicon, such as (n,p) or (n,$\alpha$). These reactions leave heavy recoil nuclei of short range which can be overshadowed by the trace of the proton or $\alpha$ particle. A detailed discussion of the Timepix3 detector response to neutrons can be found in~\cite{Bergmann2016,Bergmann2022}. 
	
	\item \textit{Penetrating particles with $\delta$-rays}. These events exhibit a nearly uniform energy-deposition profile, similar to the previous category, but are accompanied by a discernible secondary electron track ($\delta$-ray) originating from the primary particle trajectory. The presence of a $\delta$-ray provides strong evidence that the primary particle is a penetrating energetic ion. 
	
	\item \textit{Ambiguous}. This category comprises events that cannot be unambiguously assigned to any of the classes described above. 
\end{enumerate}

The classification is done manually and summarized in Table~\ref{tab:classification_overview}. The full list of observed signatures per category is provided as supplementary material.

\begin{table}[tb] 
	\centering 
	\caption{Number of events with $dE/dx > 80$\,MeV\,cm$^2$\,g$^{-1}$ per category. Labeling is done manually.} 
	\label{tab:classification_overview} 
	\begin{tabular}{l | c c | c} 
		\toprule
		Category & No. in E5 & No. in G4 & Total \\ 
		\midrule
		Ambiguous 		& 16 & 11  & 27\\
		Bragg 			& 747 &  1254 &  2001\\ 
		Fragmentation 	& 683 &  1135 &   1818\\ 
		Penetrating 	& 134 & 178 &  312\\
		Penetrating with $\delta$-ray & 6 & 9 & 15\\
		\bottomrule 
	\end{tabular} 
\end{table}

In detector E5, all six penetrating particles accompanied by $\delta$-rays lie only marginally above the selected $dE/dx$ threshold and are therefore consistent with ions of charge $Z=7$ or $Z=8$. In detector G4, eight of the nine observed $\delta$-ray events fall in the same range, while the most highly ionizing track has $dE/dx = 124$\,MeV\,cm$^{2}$\,g$^{-1}$, matching the energy loss expected for a relativistic ion with $Z=9$. None of the candidates therefore reaches the $|Z| > 10$ range targeted by the previous BSM HIP searches discussed in Sec.~\ref{sec:theory_hip}. It should be noted that the per-pixel energy measurement saturates at high ionization densities, so that the reconstructed $dE/dx$, and hence the inferred charge, represent lower limits on the actual values. 

The distinction between penetrating particles accompanied by $\delta$-rays and fragmentation-like events is not always unambiguous, particularly in the single-layer configuration. A second detector layer, ideally separated by a stopping filter, would substantially improve the discrimination between these event classes.

\section{Conclusion}
\label{sec:conclusion}
The present manuscript discussed temporally resolved radiation field characterization with two Timepix3 detectors installed at a distance of 1\,m from IP8 within the MoEDAL experiment during Pb--Pb collisions at a center-of-mass energy $\sqrt{s_{\mathrm{NN}}} = 5.02$\,TeV, the only active detector system of the experiment at the time of measurement. 

An improved ML-based methodology for single-layer particle tracking is developed and validated in particle beams with energies ranging from 100\,MeV to 149\,GeV per nucleon, corresponding to a $dE/dx$ range from $\sim$1 to $10^{4}$\,MeV\,cm$^{2}$\,g$^{-1}$. 
The elevation-angle resolution is found to improve from $\sigma_{\theta} = 2.4^{\circ}$ at $30^{\circ}$ to $\sigma_{\theta} = 0.55^{\circ}$ at $75^{\circ}$. The $dE/dx$ response is linear up to $dE/dx = 100$\,MeV\,cm$^{2}$\,g$^{-1}$ for particles impacting at $30^{\circ}$, extending to $dE/dx = 200$\,MeV\,cm$^{2}$\,g$^{-1}$ at $75^{\circ}$, before per-pixel saturation leads to an underestimation. Energy resolution and range are found to be sufficient for separating up to 11 ion species in a relativistic fragmented mixed-ion beam, demonstrating the detector's capabilities for direct and background-free detection of BSM physics with Timepix3 - even though unlikely, given the detectors' small active area - while providing information to validate simulations used to model the creation of shallow etch pits in the passive detectors that constitute the major part of the MoEDAL experiment.

The presented methodology is applied to the IP8 radiation environment decomposing the radiation field into lowly and highly ionizing particles, where a LIP is defined as a singly charged particle with an energy above $\sim$220\,MeV. For each category, particle directionality distributions and $dE/dx$ spectra were presented during and after collision periods, revealing a significant increase in the highly ionizing secondary radiation caused by the insertion of the VELO detector. By backprojecting the LIP trajectories into the physics coordinate system and unfolding the projections in the $xy$ and $xz$ planes, we measured fill-by-fill deviations of the IP8 centroid along the Cartesian unit axes $x_{\mathrm{phys}}$, $y_{\mathrm{phys}}$, and $z_{\mathrm{phys}}$ with a systematic precision of $\delta_{x}^{\mathrm{shift}} = 280\,\micron$, $\delta_{y}^{\mathrm{shift}} = 880\,\micron$, and $\delta_{z}^{\mathrm{shift}} = 1.5\,\mathrm{mm}$ evaluated by comparison of results of the different detectors and projection planes. The IP8 widths along these axes are measured at 4--6\,cm, with systematic uncertainties of $\delta_{x}^{\mathrm{width}} = 530\,\micron$, $\delta_{y}^{\mathrm{width}} = 1.7\,\mathrm{mm}$, and $\delta_{z}^{\mathrm{width}} = 2.8\,\mathrm{mm}$ and presented as a function of fill number. 5\% larger widths are found for the fills with 100\,ns bunch spacing compared with the fill at 75\,ns.

%BSM HIP signatures are searched for by extracting high-$dE/dx$ events from the data. A further restriction on visible $\delta$-rays and manual classification finds one article with the signature of a $Z=9$ penetrating ion. In this search the key Timepix3-technology limitation is the per-pixel energy saturation, which limits the ion-species separation capability above $Z = 7$, especially at lower impact angles. %Despite these limitations, the real-time readout and tracking capability of Timepix3 allows prompt candidate identification, and could trigger the early retrieval and subsequent analysis of the NTD lying along the predicted particle trajectory. 
%This limitation can be addressed either by further methodological improvements targeting the per-pixel saturation and the compensation of the volcano effect, or by moving to a different ASIC technology. The Timepix4 ASIC~\cite{Llopart_2022} is a promising candidate for the latter, offering improved spectroscopic performance at high input charge and an inherently larger sensitive area per chip, which would facilitate instrumentation with better solid-angle coverage. Its finer time binning of about 200\,ps would, combined with a bunch-crossing trigger, additionally allow individual events to be assigned to a specific bunch crossing.

BSM HIP signatures are searched for by extracting high-$dE/dx$ events from the data. A further restriction on visible $\delta$-rays and manual classification finds one particle with the signature of a $Z=9$ penetrating ion.
The key limitation of the Timepix3 technology in this search is the per-pixel energy saturation, which limits the ion-species separation capability above $Z = 7$, especially at lower impact angles. It can be addressed either by further methodological improvements targeting the per-pixel saturation and the compensation of the volcano effect, or by moving to a different ASIC technology. The Timepix4 ASIC~\cite{Llopart_2022} is a promising candidate for the latter, offering improved spectroscopic performance at high input charge and an inherently larger sensitive area per chip, which would facilitate instrumentation with better solid-angle coverage. Its finer time binning of about 200\,ps would, combined with a bunch-crossing trigger, additionally allow individual events to be assigned to a specific bunch crossing.

%The Timepix4 ASIC~\cite{Llopart_2022}, for example, offers improved spectroscopic performance at high input charge within its additional logarithmic gain mode, together with an inherently larger sensitive area per chip, facilitating instrumentation with better solid-angle coverage. Its finer time binning of about 200\,ps would, combined with a bunch-crossing trigger, additionally allow individual events to be assigned to a specific bunch crossing.
Due to the late installation of the prototype Timepix3 system in Run 2, data were only obtained during Pb--Pb collisions. For Run-3 the Timepix3-detector network was upgraded to a total of six layers, arranged in three units in a stack configuration and interleaved with neutron converters. This provides improved separation of neutral and charged particles, stopped and penetrating as well as a better impact angle determination at close to perpendicular particle impact~\cite{Smolyanskiy_2024}. These detectors were taking data within p--p and ion runs. Thus, obtained data shall allow for a comprehensive characterization of the radiation fields and to study the differences in different beam conditions.

Besides its application in high-energy physics, the presented methodology has further potential in particle therapy, where a stacked Timepix3 system is currently used to reconstruct changes in the Bragg-peak position through the reconstruction of secondary-particle trajectories~\cite{Kelleter_2024}, and in the improved determination of microdosimetric quantities, for example, inferred from the unrestricted linear energy transfer (LET), which is well approximated by $dE/dx$~\cite{CHRISTENSEN2024107252}. It is further directly applicable for radiation safety around accelerators where in contrast to current-technology detectors, in addition to the dose measurement, Timepix3 provides information about individual particle signatures, thus also being able to assess radiation field composition changes~\cite{Prelipcean_2026}. 
%Future methodology improvement focusing on the per-pixel saturation and volcano-compensation might enable precise spectroscopy at high $dE/dx$ and would thus provide a wider application potential, for example, to measure beam composition or secondary-particle contamination measurement in accelerator facilities used for radiation testing, where the current state of the art relies on single-pad diodes~\cite{Bilko_2024}.

\begin{acknowledgements}
We acknowledge support of the PS and SPS coordinators as well as all technical staff involved in successful operation during beam time.The authors B.B., D.G., P.S., and P.M. acknowledge funding from the Czech Science Foundation under Registration Number GM23-04869M. The work of the King's College team is supported in part by the Science and Technology Facilities Council (UK) under grant  UKRI4231. The work of the Institute of Space Science team is supported by the Institute of Atomic Physics (Romania) through the RoMOEDAL project, under grant CERN-RO/CDI/2024\_013/25.11.2024. VAM acknowledges support by the grant PID2024-158190NB-C21 and OV acknowledges support by the grant PID2023-151418NB-I00, both funded by MCIU/AEI/10.13039/501100011033/ FEDER, UE. OV acknowledges funding from Generalitat Valenciana CIPROM/2021/054. VAM and OV acknowledge support by MICIU/AEI grant Severo Ochoa CEX2023-001292-S. This publication has received funding from the European Union’s Horizon Europe research and innovation program under the Marie Sklodowska-Curie COFUND Postdoctoral Programme Grant Agreement No. 101081355-SMASH. The operation (SMASH project) is co-funded by the Republic of Slovenia and the European Union from the European Regional Development Fund.  The authors used Anthropic's Claude (Opus and Sonnet models) for language editing, consistency checking, and grammar and spelling corrections during the preparation of this manuscript. All output was reviewed and edited by the authors, who take full responsibility for the content of this publication. 
\end{acknowledgements}

%The participation of S.P. was partly supported by the Johannes Amos Comenius Programme (Grant No. CZ.02.01.01/00/22 008/0004590).
\bibliographystyle{spphys_1}       % APS-like style for physics
\bibliography{main}   % name your BibTeX data base

\newpage
\appendix

\section{Results of detector G4}
\begin{figure}[h]
\centering
\includegraphics[width=0.99\linewidth]{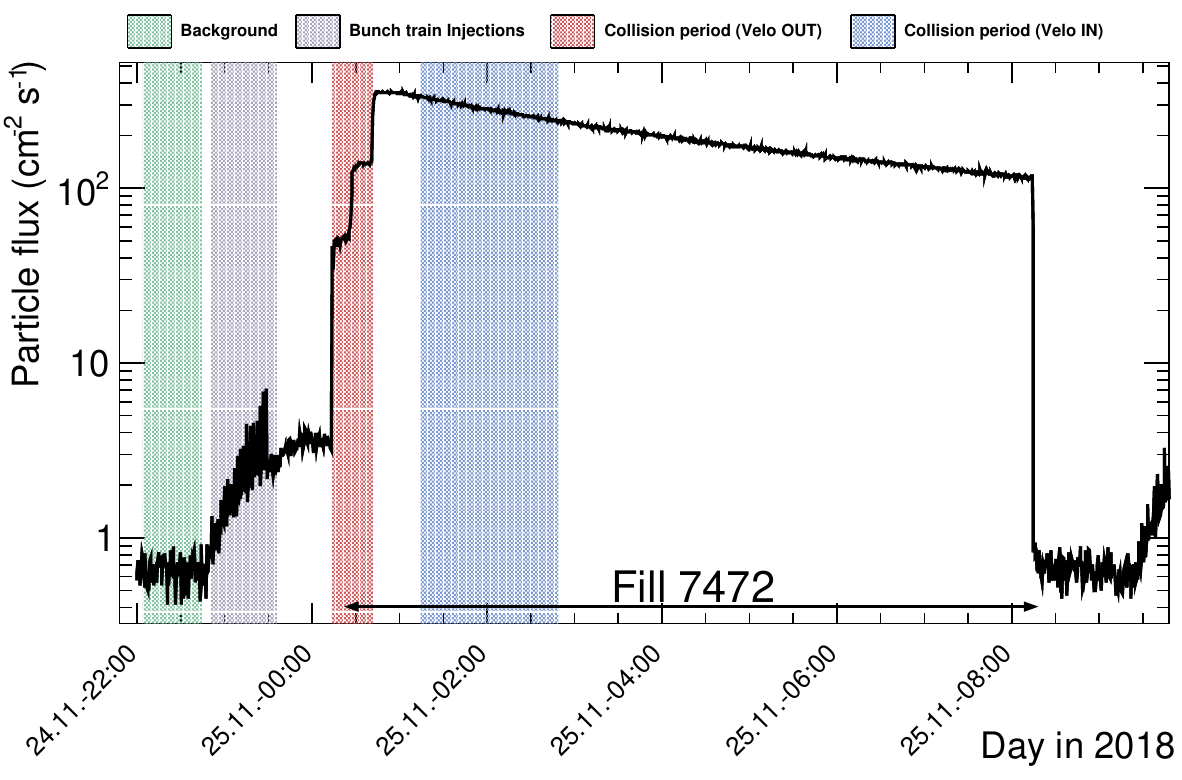}
\caption{(Same as Fig.~\ref{fig:timeline_fill_7472} but for detector G4:) Fill 7472 - 25 November 2018. Timeline of the measured particle hit rate measured with detector G4. Color-shaded areas indicate the time ranges: background, bunch injections, collision period with VELO retracted (VELO OUT) and collision period with VELO inserted (VELO IN).}
\label{fig:timeline_fill_7472_g4}
\end{figure}

\begin{figure}[h]
\centering
\includegraphics[width=0.99\linewidth]{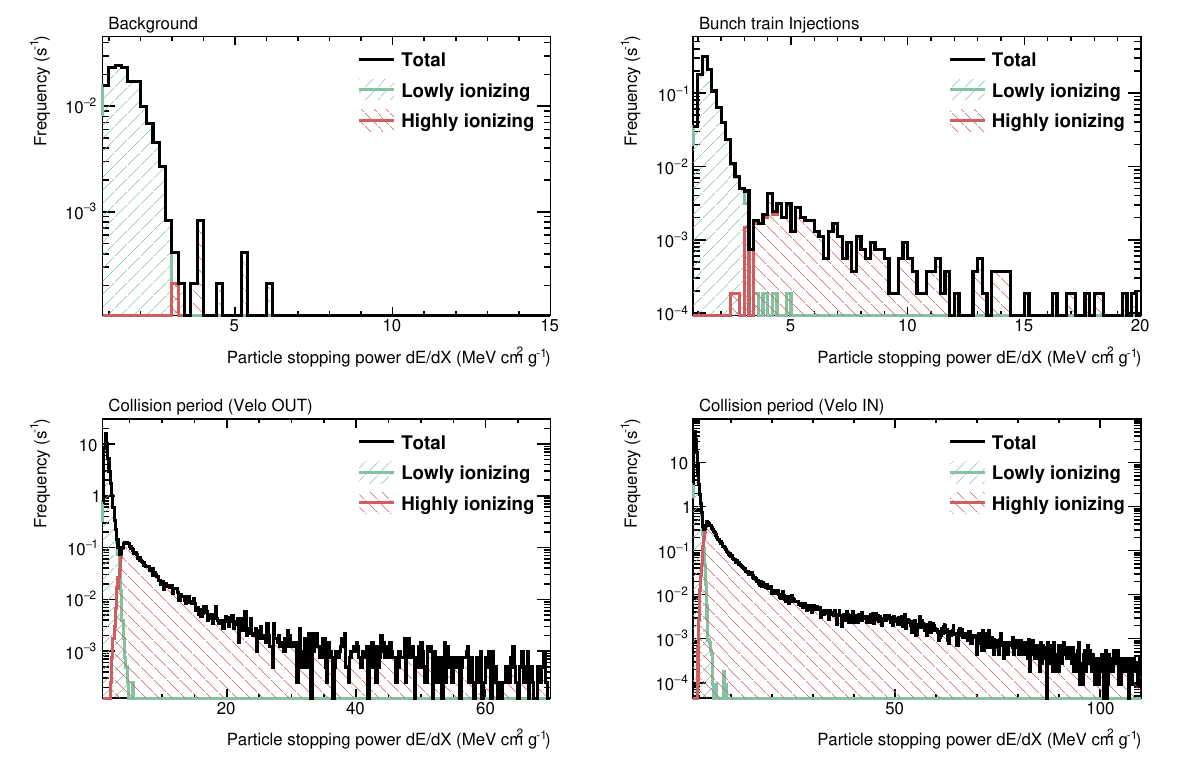}
\caption{(Same as Fig.~\ref{fig:dedx_fill_7472}, but for detector G4:) Fill 7472 - 25 November 2018. Stopping power distribution as observed in above defined regions separated for lowly (green shaded) and highly (red shaded) ionizing particle signatures for the time ranges defined in Fig.~\ref{fig:timeline_fill_7472_g4}: background, bunch injections, collision period with VELO retracted (VELO OUT) and collision period with VELO inserted (VELO IN).} % (c) and (d) Directionality map of minimum ionizing particle signatures, respectively. See text for selection criteria.}
\label{fig:dedx_fill_7472_g4}
\end{figure}

\begin{figure}[h]
\centering
\includegraphics[width=0.99\linewidth]{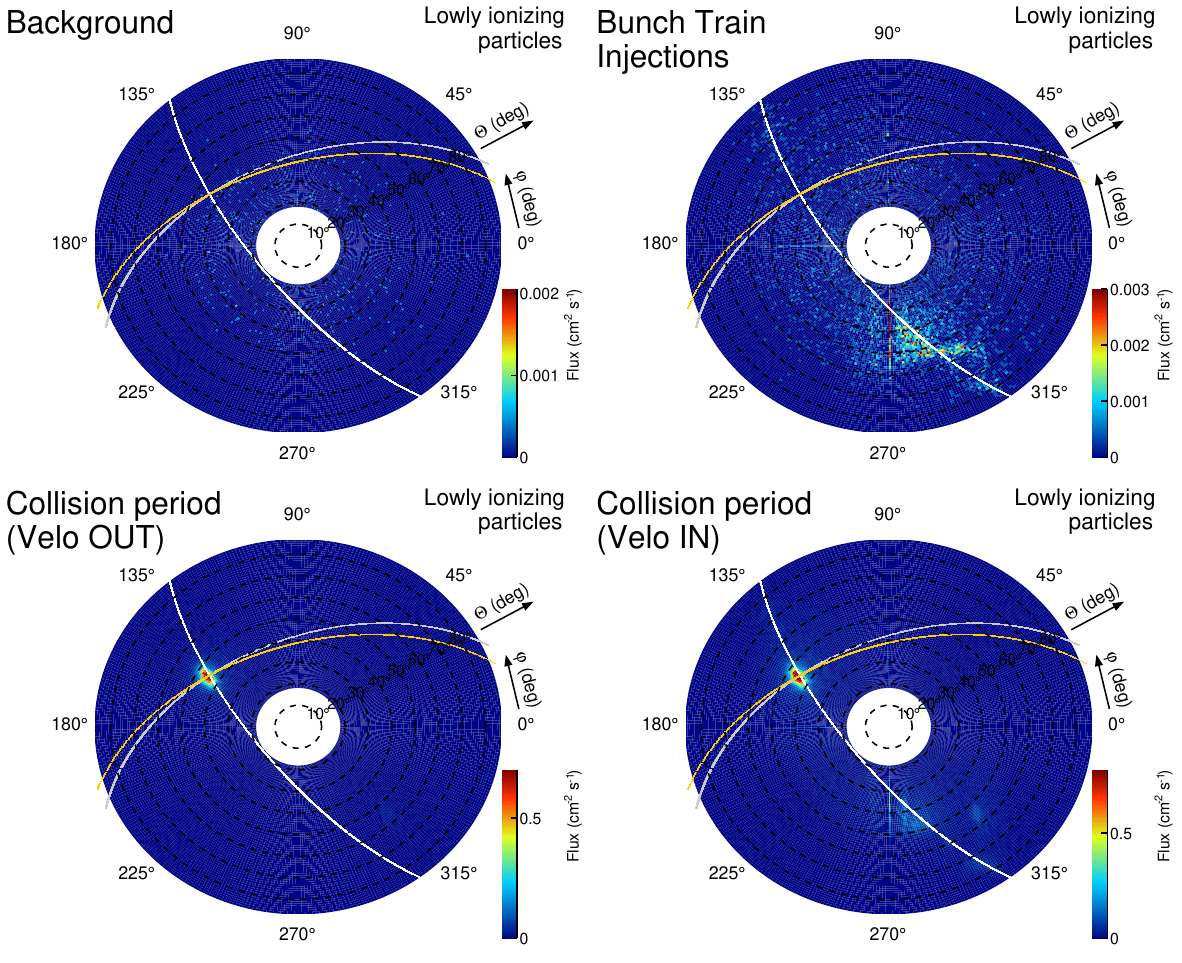}
\caption{(Same as Fig.~\ref{fig:angles_lip_fill_7472}, but for detector G4:) Fill 7472 - 25 November 2018. Directionality map of lowly ionizing particle signatures for the time ranges defined in Fig.~\ref{fig:timeline_fill_7472}: background, bunch injections, collision period with VELO retracted (VELO OUT) and collision period with VELO inserted (VELO IN). The $x$, $y$, and $z$-axis (beamline) of the physics coordinate systems are indicated by white, gray, and orange lines, respectively.}
\label{fig:angles_lip_fill_7472_g4}
\end{figure}

\begin{figure}[h]
\centering
\includegraphics[width=0.99\linewidth]{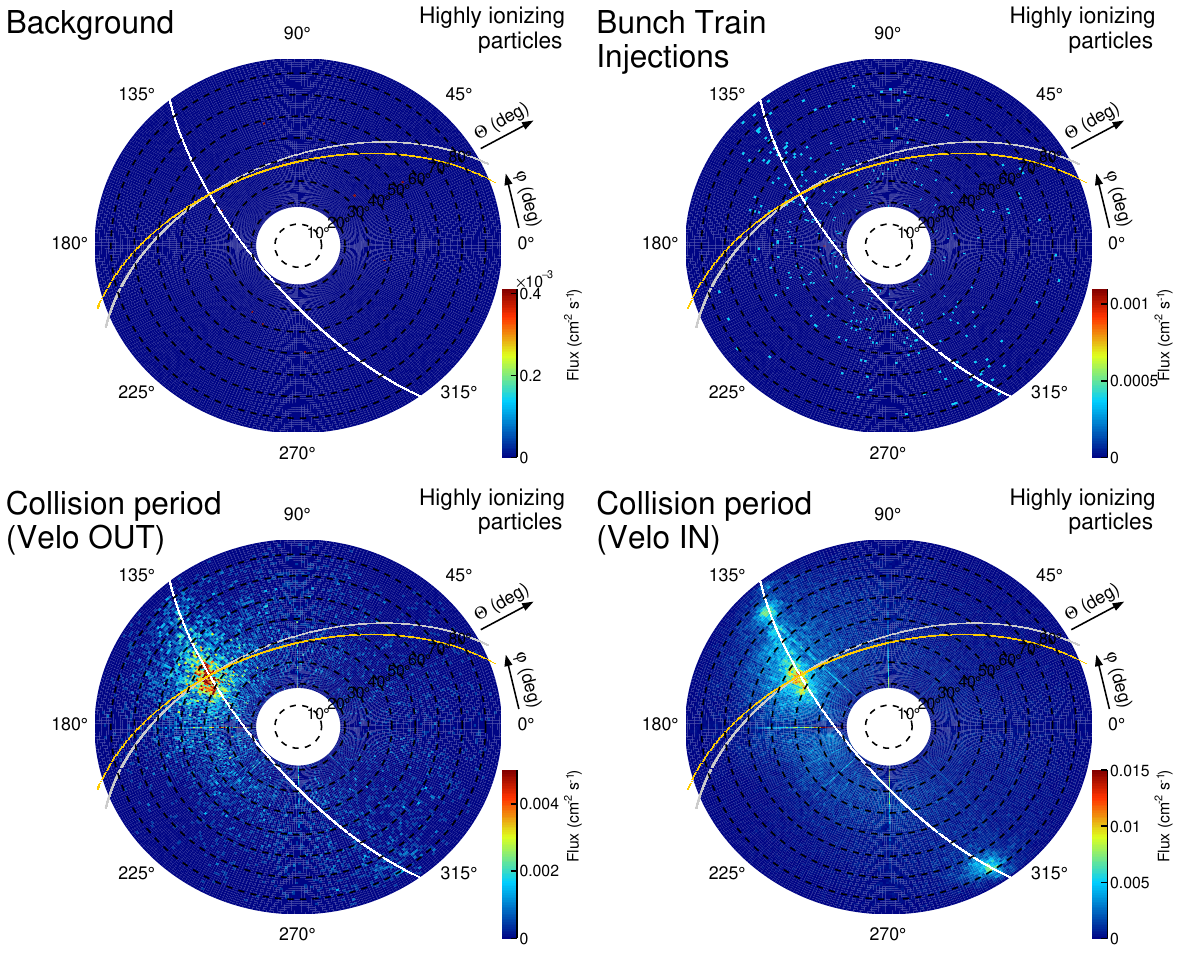}
\caption{(Same as Fig.~\ref{fig:angles_hip_fill_7472}, but for detector G4:) Fill 7472 - 25 November 2018. Directionality map of highly ionizing particle signatures for the time ranges defined in Fig.~\ref{fig:timeline_fill_7472}:  background, bunch injections, collision period with VELO retracted (VELO OUT) and collision period with VELO inserted (VELO IN). The $x$, $y$, and $z$-axis (beamline) of the physics coordinate systems are indicated by white, gray, and orange lines, respectively.}
%Fill 7472 - 25 November 2018 (detector G4). Directionality map of highly ionizing particle signatures for the time ranges defined in Fig.~\ref{fig:timeline_fill_7472}: background, bunch injections, collision period with VELO retracted (VELO OUT) and collision period with VELO inserted (VELO IN). The $x$, $y$, and $z$-axis of the physics coordinate systems are indicated by white, gray, and orange lines, respectively.
\label{fig:angles_hip_fill_7472_g4}
\end{figure}

Figure~\ref{fig:timeline_fill_7472_g4} presents the radiation level as a function of time around fill 7472 as measured with detector G4. Different time intervals indicate background, bunch injection as well as collision periods with retracted and inserted VELO. Figures~\ref{fig:dedx_fill_7472_g4},~\ref{fig:angles_lip_fill_7472_g4}, and~\ref{fig:angles_hip_fill_7472_g4} show the $dE/dx$-spectra and angle-distribution maps for LIPs and HIPs obtained with detector G4 for the four time intervals. 
Obtained results are consistent with the trends observed with detector E5, discussed in Section~\ref{sec:results}, while in this case the interaction-point ellipse is centered at ($\varphi = 147^{\circ},\theta = 44^{\circ}$).


\begin{figure}[h]
\centering
\includegraphics[width=0.99\linewidth]{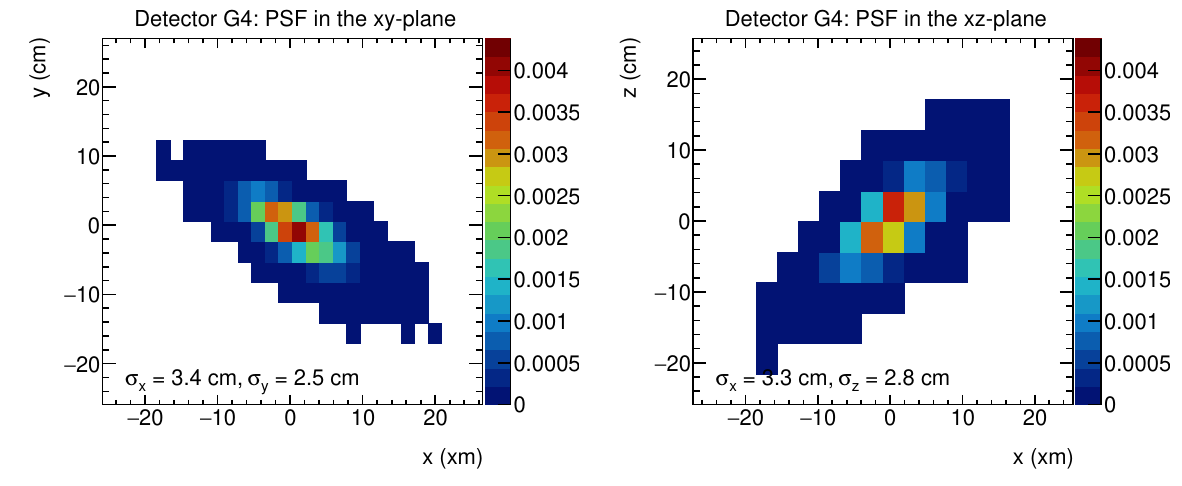}
\caption{(Same as Fig.~\ref{fig:unfolding_psf_e5}, but for detector G4:) Point spread functions in the $xy$- and $xz$-plane obtained by backprojection of the experimentally determined angular resolution.}
\label{fig:unfolding_psf_g4}
\end{figure}

\begin{figure}[h]
\centering
\includegraphics[width=0.99\linewidth]{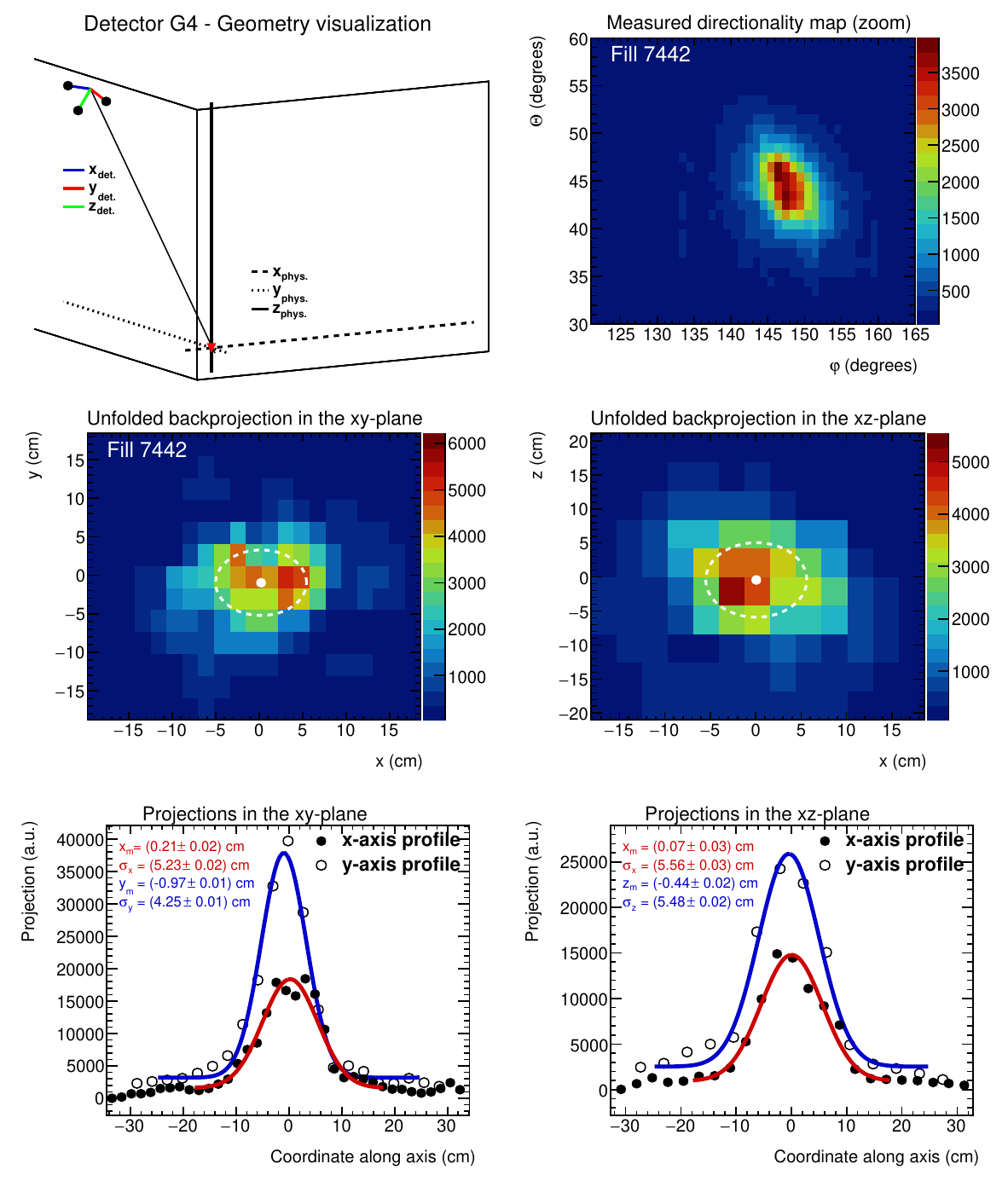}
\caption{(Same as Fig.~\ref{fig:ip_width_7444_e5}, but for detector G4:) Fill 7442 on 13 November 2018, detector G4. (\textit{top left}) Detector coordinates and Cartesian unit axes represented in the physics frame. The line indicates the trajectory defined by the centroid ($\varphi_{\textrm{centr.}},\theta_{\textrm{centr.}}$) from the measured directionality map (\textit{top right}); Unfolded backprojections to the $xy$- (\textit{middle left}) and $xz$-plane (\textit{middle right}); Projection of above histograms onto $x_{\mathrm{phys}}$, $y_{\mathrm{phys}}$ (\textit{bottom left}) and $x_{\mathrm{phys}}$, $z_{\mathrm{phys}}$ (\textit{bottom right}). These are fitted with Gaussian distributions to obtain the centroid positions and width. The fit results are graphically indicated in the \textit{middle-row} panels.}
\label{fig:ip_width_7444_g4}
\end{figure}

\end{document}